\RequirePackage{chapterbib}
\documentclass[final,hidelinks,onefignum,onetabnum]{siamart251216}

\usepackage{lipsum}
\usepackage{amsfonts}
\usepackage{graphicx}
\usepackage{epstopdf}
\usepackage{algorithmic}
\ifpdf
  \DeclareGraphicsExtensions{.eps,.pdf,.png,.jpg}
\else
  \DeclareGraphicsExtensions{.eps}
\fi

\newsiamremark{remark}{Remark}
\newsiamremark{hypothesis}{Hypothesis}
\crefname{hypothesis}{Hypothesis}{Hypotheses}
\newsiamthm{claim}{Claim}
\newsiamremark{fact}{Fact}
\crefname{fact}{Fact}{Facts}

\title{Uniqueness Of Temperature$-$Velocity Coupling In Compressible Boundary Layers \thanks{Submitted to the editors DATE.
\funding{This work was supported by the Science Challenge Project (Grant TZ2025016) and the National Natural Science Foundation of China (Grant 12372284).}
}}

\author{Xiaorui Xu\thanks{Mechanics Division, Beijing Computational Science Research Center, Beijing 100193, China
(\email{xxrcfd@csrc.ac.cn}, \email{qian.wang@csrc.ac.cn}).}
	\and Qian Wang\footnotemark[2]
}

\usepackage{amsopn}

\ifpdf
\hypersetup{
  pdftitle={Uniqueness of temperature–velocity coupling in compressible boundary layers},
  pdfauthor={Xiaorui Xu, Qian Wang}
}
\fi

\let\bibcite\svbibcite

\makeatletter
\let\arxiv@section\section
\let\arxiv@thesection\thesection
\let\arxiv@maketitle\maketitle
\let\arxiv@@maketitle\@maketitle
\let\arxiv@title\@title
\let\arxiv@author\@author
\let\arxiv@thanks\thanks
\newcommand{\arxivstartsupplement}{%
  \clearpage
  \def\siampretitle{Supplementary Materials: }%
  \def\siamprelabel{SM}%
  \let\section\arxiv@section
  \let\thesection\arxiv@thesection
  \let\maketitle\arxiv@maketitle
  \let\@maketitle\arxiv@@maketitle
  \let\@title\arxiv@title
  \let\@author\arxiv@author
  \let\thanks\arxiv@thanks
  \gdef\@thanks{}%
  \setcounter{page}{1}%
  \setcounter{section}{0}%
  \setcounter{subsection}{0}%
  \setcounter{subsubsection}{0}%
  \setcounter{equation}{0}%
  \setcounter{theorem}{0}%
  \setcounter{figure}{0}%
  \setcounter{table}{0}%
  \setcounter{algorithm}{0}%
  \setcounter{footnote}{0}%
  \renewcommand{\theHsection}{supp.\arabic{section}}%
  \renewcommand{\theHequation}{supp.\arabic{section}.\arabic{equation}}%
  \renewcommand{\theHtheorem}{supp.\arabic{section}.\arabic{theorem}}%
  \renewcommand{\theHfigure}{supp.\arabic{figure}}%
  \renewcommand{\theHtable}{supp.\arabic{table}}%
  \CitationPrefix{SM}%
}
\makeatother

\begin{document}

\maketitle

\begin{abstract}
	{\color{black}
	Temperature–velocity relations are fundamental to the modeling of compressible turbulent boundary layers and are commonly derived from particular solutions of the total-enthalpy equation. However, the uniqueness of such particular solutions has not been established rigorously. In this work, we address this issue in {\color{black}three} steps. First, we derive the divergence-form total-enthalpy equation for compressible boundary layers and show that it is a quasilinear elliptic partial differential equation. 
	{\color{black} Second, we prove the existence of a classical solution to the quasilinear equation and establish the corresponding mixed-corner regularity conditions.
	Finally}, using a nonlinear comparison principle for quasilinear elliptic equations subject to mixed boundary conditions, we prove that, under standard physical assumptions, the total-enthalpy equation admits a unique solution for both laminar and turbulent compressible boundary layers over flat and curved surfaces. As a consequence, the associated temperature–velocity relations are unique. This resolves a longstanding ambiguity and provides a rigorous mathematical foundation for the analysis and simulation of compressible wall-bounded flows. 
}
\end{abstract}


\section{Introduction}\label{section:Introduction}

Compressible wall-bounded turbulent flows are essential in many scientific and engineering fields, such as atmospheric physics and aerospace engineering. 
Temperature–velocity relations are widely used in modeling compressible turbulent boundary layers.
A prominent example is wall modeling for compressible boundary layers \cite{VAN1951, Zhang2012, Trettel2016, Griffin2021, Griffin_Fu_Moin_2023, Debroeyer2024, romanelli2025efficient}, which has seen renewed interest because of its ability to dramatically reduce the computational cost of simulating compressible wall-bounded turbulence. In such models, the compressible boundary-layer velocity is typically obtained by transforming its incompressible counterpart and closing the system with an algebraic temperature–velocity relation. Beyond wall modeling, these temperature–velocity relations are also employed in function-enrichment strategies for compressible turbulence \cite{xu2025wall}, vortex-dynamics studies \cite{o2003structure}, supersonic jet simulations \cite{liu2019effect}, corner-flow computations \cite{jin2023effect}, supersonic boundary-layer experiments \cite{jiang2023megahertz}, and turbofan jet-noise analyses \cite{khavaran2018green}.

Given their importance, numerous temperature–velocity relations have been developed. An early and influential example is the Crocco–Busemann (C–B) relation \cite{busemann1931handbuch,crocco1932sulla}, derived under the assumption of a unity Prandtl number. Subsequent studies extended this relation to nonunity Prandtl numbers by introducing a recovery factor, as in van Driest’s model \cite{van1955turbulent} and Walz’s equation \cite{waltz1969boundary}, and by applying perturbation theory \cite{whitfield1977velocity}. Further refinements, including semi-empirical corrections calibrated with {\color{black}direct numerical simulation (DNS)} data, were proposed to improve predictions for non-adiabatic boundary layers \cite{duan2011direct}. A major advance is the generalized Reynolds analogy (GRA) \cite{zhang2014generalized}, which provides a unified framework that recovers earlier relations as special cases.
According to the GRA theory, the similarity between the Reynolds-averaged momentum and energy equations yields the following particular solution for the total enthalpy:
\begin{equation}
	\label{eqn:GRA}
	\bar{H}_g - \bar{H}_w = U_w \bar{u},
\end{equation}
where $\bar{H}_g = C_p \bar{T} + r_g \bar{u}^2/2$ denotes the general recovery enthalpy, $\bar{u}$ is the streamwise velocity, and $\bar{T}$ is the temperature. Owing to the no-slip condition, the velocity is zero at the wall, where the enthalpy reduces to $\bar{H}_w = C_p \bar{T}_w$, with $\bar{T}_w$ denoting the wall temperature. In addition, $C_p$ is the specific heat capacity at constant pressure, and $U_w$ is a proportionality constant with the dimension of velocity. The general recovery factor $r_g$ is a mean-field quantity that is often approximated as a constant. {\color{black}Under adiabatic-wall conditions, it reduces to the usual recovery factor, namely $r_g=r=Pr^{1/3}$.} This approximation leads to the following simple yet effective quadratic temperature--velocity relation:
\begin{equation}
	\label{eqn:GRA_temp_vel}
	\bar{T} = \bar{T}_w + \frac{U_w}{C_p}\bar{u} - \frac{r_g}{2C_p}\bar{u}^2,
\end{equation}
which encompasses the relations discussed above.
The recent developments of the GRA theory are presented in works such as \cite{chen2025mean} and \cite{yang2025zonal}.

Despite their central role in both academic and engineering analyses, the existing temperature–velocity relations for compressible boundary layers are typically obtained from particular solutions of the total-enthalpy equation \cite{busemann1931handbuch,crocco1932sulla,zhang2014generalized}. This raises a basic yet unresolved question: 
\emph{Does the total-enthalpy equation admit a unique solution once the density and velocity fields are specified, and therefore a unique temperature–velocity relation?}

The absence of a uniqueness proof is striking. If multiple solutions of the total-enthalpy equation exist, the resulting temperature–velocity relations would depend on which solution is selected, introducing uncertainty into simulations and predictions. This ambiguity would undermine methods that rely on these relations, including wall models. At the same time, DNS \cite{duan2011direct} and experiments \cite{squire1985relationship,fernholz1980critical} consistently reveal an almost universal quadratic temperature–velocity relation, yet the origin of this universality has not been explained from first principles.
Despite these concerns, the issue remains underexplored.
Most existing studies analyze the full governing equation system rather than the energy equation in isolation, and they often impose restrictive assumptions, including isentropic conditions \cite{wang2015local,long2021local}, enforcement of the C-B relation \cite{hastings1971uniqueness}, constant critical parameters such as $Pr$ and $\rho\mu$ \cite{bashkin1968uniqueness}, or sufficiently small initial data \cite{wang2025well}. 
{\color{black}The principal differences between representative existing results and the present work are summarized in Table~\ref{tab:comparison-existing-results}.
\begin{table}[htbp]
	\centering
	\scriptsize
	\caption{{\color{black}Comparison with representative mathematical results for compressible boundary layers.}}
	\label{tab:comparison-existing-results}
	\setlength{\tabcolsep}{3pt}
	\begin{tabular}{@{}p{0.15\linewidth}p{0.24\linewidth}p{0.29\linewidth}p{0.272\linewidth}@{}}
		\hline
		Reference & Problem addressed & Principal assumptions & Main conclusion \\
		\hline
		Bashkin \cite{bashkin1968uniqueness} 
		& 3D laminar boundary-layer equations 
		& Self-similar setting; constant critical parameters 
		& Uniqueness of self-similar solutions (restricted to similarity class)\\
		\hline
		Wang--Xie--Yang \cite{wang2015local} 
		& Unsteady compressible Prandtl equations (2D) 
		& Isentropic flow; monotonic velocity; streamwise periodicity; analytic data 
		& Local well-posedness (time-dependent, flat boundaries; no turbulence)\\
		\hline
		Wang--Zhao \cite{wang2025well} 
		& 2D unsteady compressible boundary-layer equations 
		& Analytic small data; streamwise periodicity; constant pressure; simplified viscosity 
		& Local well-posedness (time-dependent, flat boundaries; no turbulence)\\
		\hline
		Present work 
		& 3D steady total-enthalpy equations 
		& Prescribed density/velocity; general nonlinear viscosity; positive diffusion; mixed Dirichlet--Neumann BCs 
		& Existence \& uniqueness (laminar \& turbulent; flat \& curved surfaces) \\
		\hline
	\end{tabular}
\end{table}
}
%

In this paper, we rigorously prove that the steady total-enthalpy equation for a compressible boundary layer admits a unique solution when the density and velocity fields are prescribed, and therefore yields a unique temperature–velocity relation.
The result holds for both laminar and turbulent boundary layers, and it remains valid for flows over flat as well as curved surfaces.
{\color{black} The uniqueness analysis relies solely on the Lipschitz continuity of the relevant physical fields, a regularity assumptions commonly employed in mathematical physics \cite{miculescu2007sufficient} and boundary layer theory \cite{schlichting1961boundary}}, 
and does not require stronger assumptions such as a constant Prandtl number or a prescribed viscosity law. With these assumptions in place, the {\color{black}uniqueness} proof proceeds in two steps.
First, within boundary-layer theory, we reformulate the original non-uniformly elliptic total-enthalpy equation in divergence form, thereby obtaining a uniformly quasilinear elliptic partial differential equation (PDE) that preserves the underlying physics while rendering the mathematical analysis more tractable.
Second, using a nonlinear comparison principle and a Poincaré inequality for quasilinear PDEs subject to mixed Dirichlet–Neumann boundary conditions \cite{gilbarg1977elliptic,salsa2016partial}, we prove that the total-enthalpy equation admits a unique solution for both laminar and turbulent compressible boundary layers over flat and curved surfaces. 
Consequently, the associated temperature–velocity relation is uniquely determined.
This proof resolves a longstanding ambiguity by establishing a unique, universal temperature–velocity coupling in wall-bounded turbulence, thereby explaining the robust collapse of compressible boundary-layer data observed in experiments and DNS.

It is important to emphasize that numerous temperature–velocity relations \cite{busemann1931handbuch,crocco1932sulla,waltz1969boundary,duan2011direct,zhang2014generalized} are currently employed in engineering practice, and these may be viewed as approximations, at different levels of fidelity, to the exact temperature–velocity relation. The aim of the present work is not to claim that only one of these existing relations is correct. Rather, by establishing the uniqueness of the total-enthalpy solution, we show that all such relations can be interpreted as approximations to the exact relation associated with the unique solution of the total-enthalpy equation. In this way, their practical success is placed on a firmer theoretical basis, supporting their continued and confident use in a wide variety of models and methods.

{\color{black}
 For the completeness of the theory, we also establish the existence results by a Leray--Schauder fixed-point theorem \cite{chen1998second} argument and give the corresponding mixed-corner conditions for the quasilinear problem. The latter conditions are consistent with the weighted regularity theory for elliptic problems on corner domains \cite{grisvard2011elliptic,dauge1988elliptic}.
 While the uniqueness proof requires only the Lipschitz continuity of the solution, the existence of such a Lipschitz solution demands the velocity field to be of class $C^{1,\beta}$ for some $\beta>0$.
}

{\color{black}The remainder of this paper is organized as follows. In $\S$~\ref{sec:Laminar flat-plate case}, we formulate the laminar flat-plate boundary-layer problem, examine the asymptotic relationship between the original boundary-layer equation and its uniformly elliptic counterpart, and establish the existence and uniqueness of the total-enthalpy solution. In $\S$ \ref{sec:Turbulent case}, the analysis is extended to compressible turbulent boundary layers over both flat and curved surfaces. The combined existence and uniqueness theorem is stated in $\S$ \ref{sec:main uniqueness theorem}. Finally, conclusions are summarized in $\S$ \ref{sec:conclusion}.}

\section{Compressible laminar flat-plate boundary layer}\label{sec:Laminar flat-plate case}

In this section, we examine the steady three-dimensional total-enthalpy equation for a compressible laminar boundary layer over a flat plate, as illustrated in Fig. \ref{fig:bl_plate}. 
{\color{black}As shown in Fig. \ref{fig:bl_plate}, the domain $\Omega \subset \mathbb{R}^n$ is a bounded open set satisfying the interior sphere condition. Its boundary is decomposed as $\partial \Omega = \Gamma_D \cup \Gamma_N$, where $\Gamma_D$ and $\Gamma_N$ denote the Dirichlet and Neumann parts of the boundary, respectively, with $\Gamma_D \cap \Gamma_N = \emptyset$.} 
The mathematical assumptions and the rigorous proof of {\color{black} existence and uniqueness} for the total-enthalpy solution, under prescribed density and velocity fields, are presented in the following subsections.

\subsection{Mathematical assumptions}\label{sec:notations and assumptions}

\begin{itemize}
\item The prescribed density $\rho$ is Lipschitz continuous and {\color{black} the prescribed velocity field $\mathbf V=(u,v,w)$ belongs to $C^{1,\alpha}(\overline\Omega)$ with some $0<\alpha<1$. }
\item The molecular dynamic viscosity $\mu=\mu(u,H)>0$ and the laminar Prandtl number $Pr=Pr(u,H)>0$ are {\color{black} continuously differentiable with respect to $(u,H)$}. Furthermore, $\mu/Pr\geq\lambda>0$ {\color{black} and $|\mu(x,H)|+\left|\frac{\mu(x,H)}{Pr(x,H)}\right|\leq C(1+|H|^{\tilde{\eta}})$, $1/2 \le \tilde{\eta} <1$  as $|H|\rightarrow\infty$}, which are readily satisfied by viscosity laws such as Sutherland's law or the power law \cite{white2006viscous}.
\item {\color{black}(Mixed-corner conditions) The domain $\Omega$ is bounded and connected, with $|\Gamma_D|>0$.
Its boundary is $C^{1,1}$ except along finitely many
disjoint closed $C^{1,1}$ Dirichlet--Neumann edges, where exactly two $C^{1,1}$ faces meet at interior angles
$0<\omega_*\leq\omega\leq\omega^*<\pi/2$, as shown in Fig.~\ref{fig:existence-corner}.
No other edges, corners, or vertices are present. 
The boundary data are sufficiently regular (e.g., $H_b \in C^{1,\beta}(\Gamma_D)$ and $f \in C^{0,\beta}(\Gamma_N)$, for some $\beta>0$).}
\end{itemize}

{\color{black}
\begin{remark}
	While the uniqueness proof requires only the Lipschitz continuity of the physical fields, the existence of such a solution demands the velocity fields to be of class $C^{1,\beta}$ for some $\beta>0$.
	The growth conditions of $\mu$ and $\mu/Pr$ are readily met by standard viscosity models: Sutherland's law scales as $\mathcal{O}(|H|^{0.5})$, and the power law scales as $\mathcal{O}(|H|^{0.8})$ \cite{white2006viscous}, as $|H|\rightarrow\infty$.
\end{remark}
}

\subsection{ {\color{black}Problem formulation}}\label{sec:problem formulation}

The steady three-dimensional total-enthalpy equation in compressible laminar boundary layer \cite{schlichting1961boundary} over a flat plate can be written as
\begin{equation}
	\frac{\partial (\rho u H)}{\partial x} + \frac{\partial (\rho v H)}{\partial y} +
	\frac{\partial (\rho w H)}{\partial z}
	= \frac{\partial}{\partial y} \left[ \frac{\mu}{Pr} \frac{\partial H}{\partial y} \right]
	+ \frac{\partial}{\partial y} \left[\mu \left(1-\frac{1}{Pr}\right) \frac{\partial}{\partial y} \left(\frac{u^2}{2}\right)\right].
	\label{eqn:compr_lam_bl}
\end{equation}
Here $\rho$ is the density; $u$, $v$, and $w$ are respectively the velocity components in the streamwise ($x$), wall-normal ($y$), and spanwise ($z$) directions; $H=C_p T + u^2/2$ is the total enthalpy; $T$ is the temperature; $\mu= \mu(T)=\mu (H,u)$ is the molecular dynamic viscosity; {\color{black}$Pr$ is the Prandtl number.}

\begin{figure}[htbp!]
	\centering
	\includegraphics[width=0.6\textwidth]{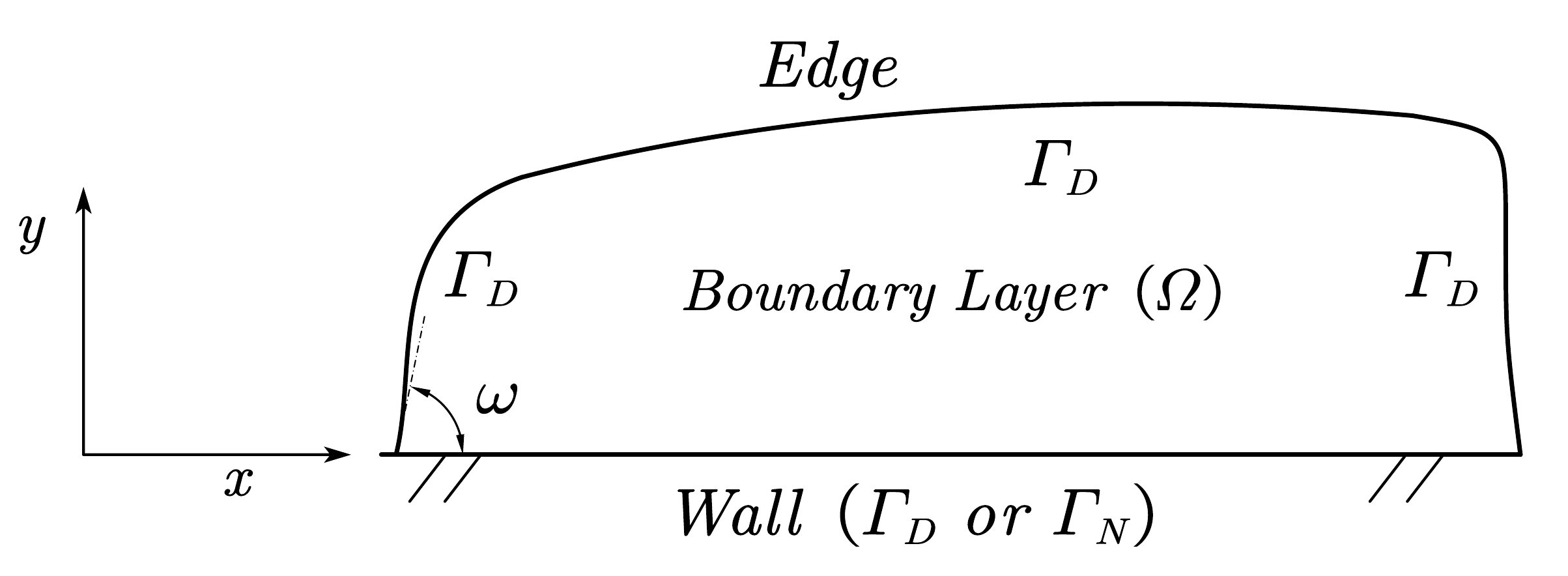}
	\caption{{\color{black} Geometry of the three-dimensional compressible flat-plate boundary layer in the $x$-$y$ plane.}}
	\label{fig:bl_plate}
\end{figure}

On the right-hand side of \eqref{eqn:compr_lam_bl}, only wall-normal gradients of the streamwise velocity and total enthalpy are retained, since gradients in the streamwise and spanwise directions are relatively small. {\color{black}To use uniformly elliptic PDE theory, we introduce the divergence-form problem by reinstating the streamwise and spanwise diffusion terms for $u$ and $H$. The relation between the original boundary-layer equation and this uniformly elliptic equation is asymptotic, rather than an exact identity. The following asymptotic results in Section \ref{sec:asymptotic relation} make this distinction precise under the classical thin-boundary-layer scaling \cite{schlichting1961boundary}.}
The divergence-form of the total-enthalpy equation is
	\begin{equation}
		\frac{\partial (\rho u H)}{\partial x} + \frac{\partial (\rho v H)}{\partial y} +
		\frac{\partial (\rho w H)}{\partial z}
		= \nabla \cdot \left( \frac{\mu}{Pr} \nabla H \right) + \nabla \cdot \left[\mu \left(1-\frac{1}{Pr} \right) \nabla \left(\frac{u^2}{2}\right) \right].
		\label{eqn:compr_bl_div}
	\end{equation}
The boundary conditions, as depicted in Fig. \ref{fig:bl_plate}, are defined as
\begin{equation}	  
	H |_{\Gamma_D}=H_b, \quad \left. \frac{\mu}{Pr} \frac{\partial H}{\partial n} \middle|_{\Gamma_N} \right.=f,
	\label{eqn:compr_lam_bc}
\end{equation}
where $H_b$ is the prescribed total-enthalpy on the boundary $\Gamma_D$, $\frac{\mu}{Pr} \frac{\partial H}{\partial n}|_{\Gamma_N}=\kappa \frac{\partial T}{\partial n}|_{\Gamma_N}$ is the heat flux on $\Gamma_N$,	and $\kappa=C_p \mu/Pr$ is the thermal conductivity.
The wall is adiabatic when $f = 0$, and is isothermal when $\Gamma_N = \emptyset$. {\color{black}The no-slip boundary condition, $u=v=w=0$, is applied at the wall.}
{\color{black}
Then the total-enthalpy equation with boundary conditions can be written as follows:}
\begin{equation}
	\begin{cases}		
		&\frac{\partial (\rho u H)}{\partial x} + \frac{\partial (\rho v H)}{\partial y} +
		\frac{\partial (\rho w H)}{\partial z}
		= \nabla \cdot \left( \frac{\mu}{Pr} \nabla H \right) + \nabla \cdot \left[\mu \left(1-\dfrac{1}{Pr} \right) \nabla \left(\frac{u^2}{2}\right) \right],
		\\
		& H |_{\Gamma_D}=H_b, \quad \left. \frac{\mu}{Pr} \frac{\partial H}{\partial n} \middle|_{\Gamma_N} \right.=f,
	\end{cases}
	\label{eqn:total_entropy}
\end{equation}
given the density and velocity.

{\color{black} 
For convenience in later analysis, we define
\begin{equation*}
	\mathcal{H}_{\Gamma_D}^1(\Omega)
	=
	\{u \in \mathcal{H}^1(\Omega) \mid \gamma(u)=0 \text{ on } \Gamma_D\}
\end{equation*}
to denote the subspace of $\mathcal{H}^1(\Omega)$ consisting of functions with vanishing trace on $\Gamma_D$. Here, $\mathcal{H}^1(\Omega)$ is the Sobolev space equipped with the norm
\begin{equation*}
	\|u\|_{\mathcal{H}^1(\Omega)}^2
	=
	\|u\|_{L^2(\Omega)}^2+\|\nabla u\|_{L^2(\Omega)}^2,
\end{equation*}
and $\gamma:\mathcal{H}^1(\Omega)\to L^2(\partial\Omega)$ is the trace operator. 
}

\begin{figure}[htbp]
	\centering
	\includegraphics[width=0.47\linewidth]{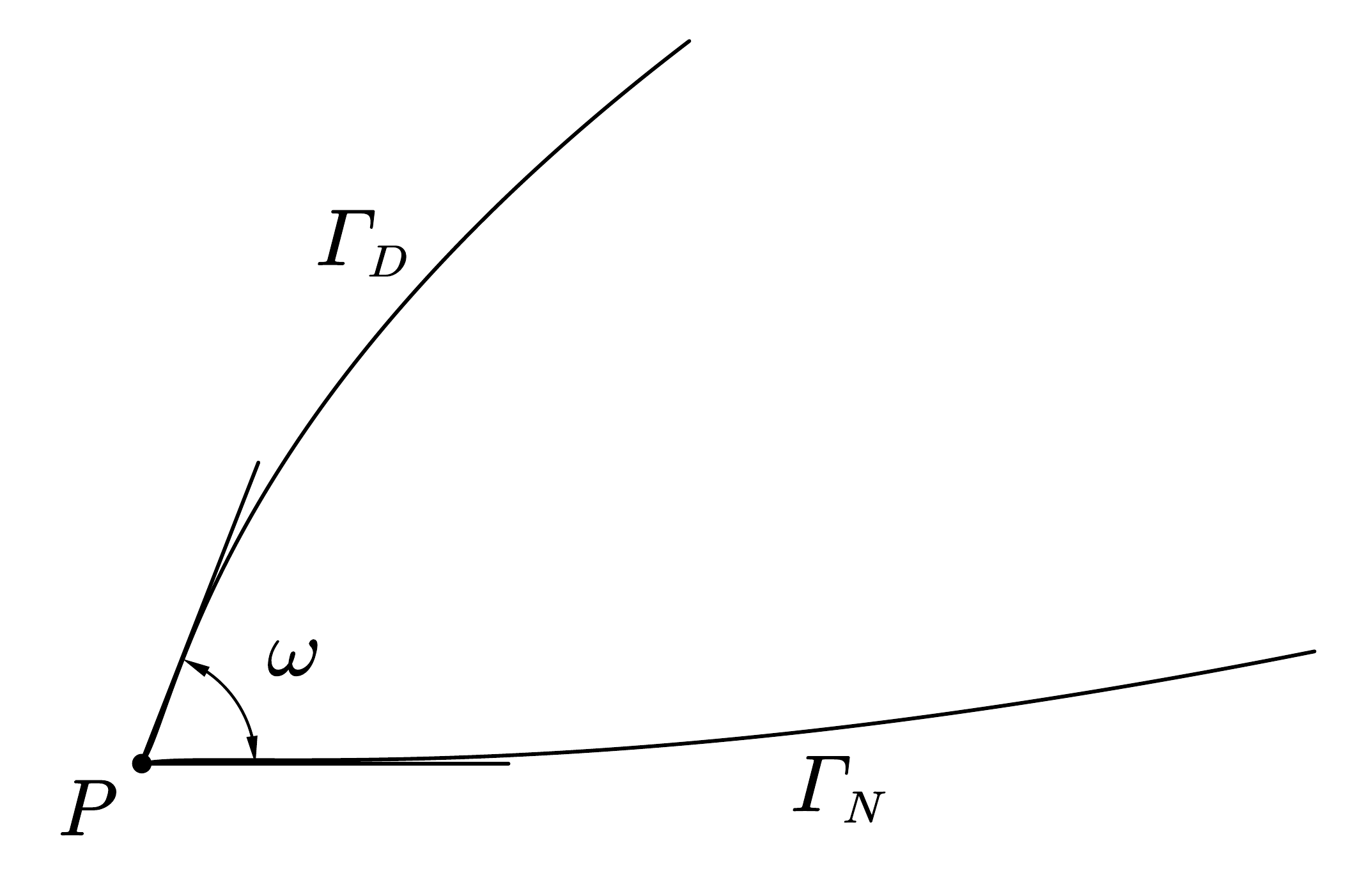}\hfill
	\includegraphics[width=0.47\linewidth]{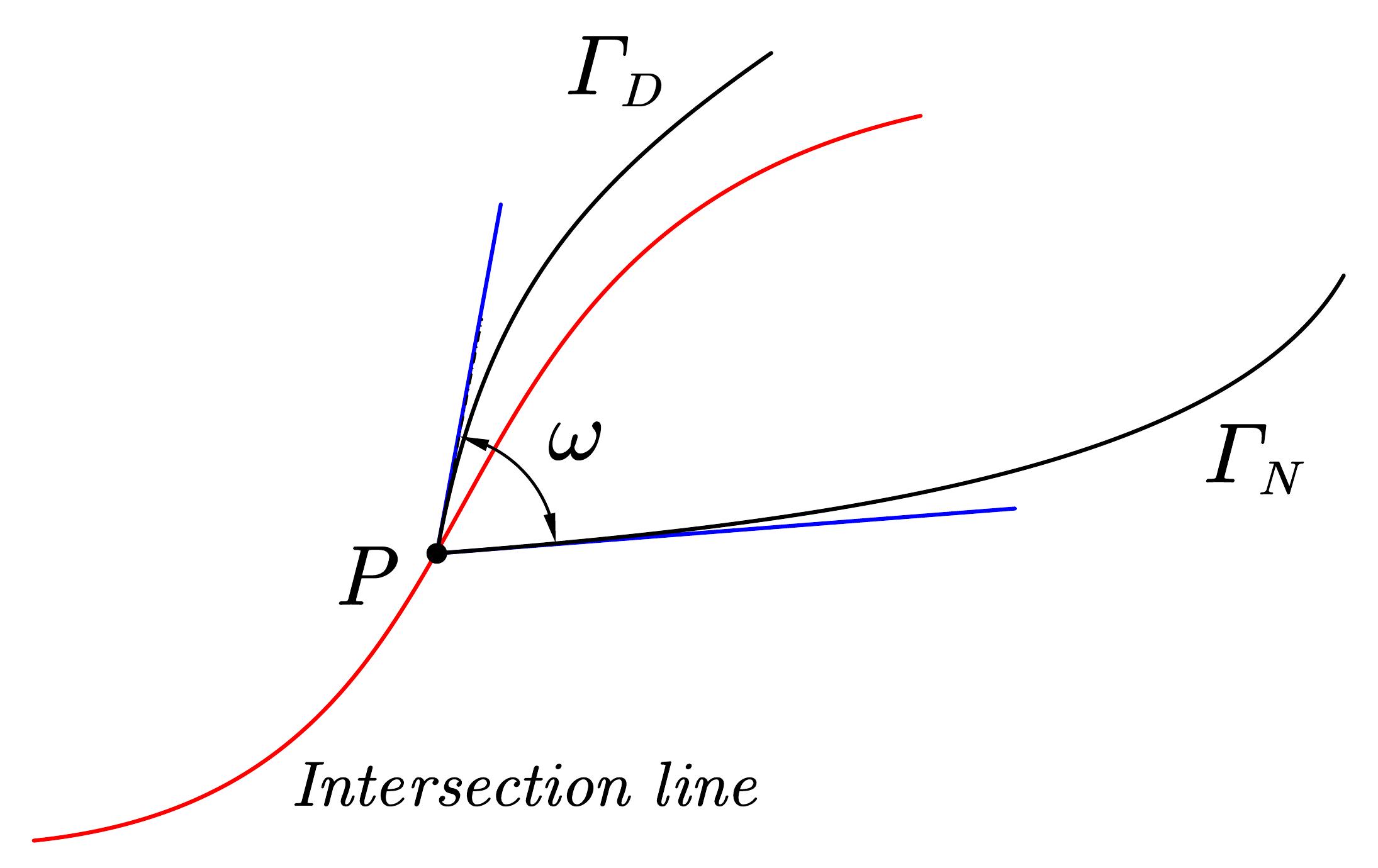}
	\caption{{\color{black}Mixed Dirichlet--Neumann corner at $P$. The interior angle between the two boundary portions is $\omega$; the right panel shows the transverse two-dimensional section of a three-dimensional mixed-boundary edge.}}
	\label{fig:existence-corner}
\end{figure}

{\color{black}
\subsection{Asymptotic relation between \eqref{eqn:compr_lam_bl} and \eqref{eqn:compr_bl_div}}
\label{sec:asymptotic relation}

Let $\boldsymbol{x}=(x,y,z)$, let $\mathbf V=(u,v,w)$ be the prescribed velocity field, and write $H_x=\partial H/\partial x$, with $H_y$ and $H_z$ defined analogously.

The purpose of this subsection is to show that the solution of \eqref{eqn:compr_lam_bl} and its continuation to \eqref{eqn:compr_bl_div} differ only by a small perturbation. 
We assume that both solutions are $C^1$ on $\overline\Omega$ and satisfy the same, parameter-independent boundary conditions. The prescribed physical fields and constitutive coefficients satisfy the regularity assumptions in Section \ref{sec:notations and assumptions}. The differential operators below are understood in the distributional sense, with values in $\mathcal H^{-1}(\Omega)$. Here, the space $\mathcal{H}^{-1}(\Omega)$ denotes the dual space of $\mathcal{H}^1_0(\Omega)$, where $\mathcal{H}^1_0(\Omega)$ consists of functions in $\mathcal{H}^1(\Omega)$ vanishing on the boundary \cite{evans2022partial}.

Set
\begin{equation*}
 a(H)=\frac{\mu(u,H)}{\mathrm{Pr}(u,H)},\qquad
 b(H)=\mu(u,H)\left(1-\frac{1}{\mathrm{Pr}(u,H)}\right),
 \qquad K=\frac{u^2}{2}.
\end{equation*}
Here $u$, and hence $K$, is prescribed. In the original dimensional variables, define the wall-normal and tangential differential operators by
\begin{equation}
\begin{aligned}
 \mathcal D_0(H)
  &=\partial_y\!\left(a(H)H_y\right)
   +\partial_y\!\left(b(H)K_y\right)
   -\nabla\!\cdot\left(\rho\mathbf VH\right),\\
 \mathcal D_{\tau}(H)
 &=\partial_x\!\left(a(H)H_x\right)
   +\partial_z\!\left(a(H)H_z\right)
  +\partial_x\!\left(b(H)K_x\right)
   +\partial_z\!\left(b(H)K_z\right).
\end{aligned}
\label{eqn:thin-layer-dimensional-operators}
\end{equation}
Therefore, the original equation \eqref{eqn:compr_lam_bl} is $\mathcal D_0(H)=0$, whereas the divergence-form equation \eqref{eqn:compr_bl_div} is
\begin{equation}
 \mathcal D_0(H)+\mathcal D_{\tau}(H)=0.
 \label{eqn:thin-layer-dimensional-equations}
\end{equation}
In the present formulation, the divergence operators are interpreted distributionally as the divergences of fluxes depending on $H$ and $\nabla H$. Thus, for $H\in C^1(\overline\Omega)$, both operators take values in $H^{-1}(\Omega)$.

Let $L$ and $\delta$ denote the tangential and wall-normal length scales, respectively, and put $\varepsilon=\delta/L\ll1$. Introduce the nondimensional coordinates
\begin{equation*}
 X=\frac{x}{L},\qquad Y=\frac{y}{\delta},\qquad Z=\frac{z}{L}.
\end{equation*}
Since $\partial_x=L^{-1}\partial_X$, $\partial_y=\delta^{-1}\partial_Y$, and $\partial_z=L^{-1}\partial_Z$, two tangential derivatives carry the factor $\varepsilon^2$ relative to two wall-normal derivatives after division by the common wall-normal scale $\delta^{-2}$. More precisely, let $\mathcal C_0$ be the nondimensional operator containing the terms retained in \eqref{eqn:compr_lam_bl}, and let $\widehat{\mathcal C}_{\tau}$ be the nondimensional tangential diffusion operator after its factor $\varepsilon^2$ has been removed. Then \eqref{eqn:compr_bl_div} can be written as
\begin{equation}
 \mathcal C_0(H)+\eta\widehat{\mathcal C}_{\tau}(H)=0,
 \qquad \eta=\varepsilon^2.
 \label{eqn:thin-layer-scaled}
\end{equation}
At $\eta=0$, this is the nondimensional form of the original boundary-layer equation, while $\eta=\varepsilon^2$ gives the nondimensional form of the uniformly elliptic equation. In other words, it is the tangential diffusion contribution, rather than the normalized operator $\widehat{\mathcal C}_{\tau}$ itself, that is of order $O(\varepsilon^2)$ relative to wall-normal diffusion. This is the classical thin-boundary-layer ordering \cite{schlichting1961boundary}.

Let
\begin{equation}
 \mathcal X=C^1(\overline\Omega),
 \qquad \|H\|_{\mathcal X}=\|H\|_{C^0(\overline\Omega)}+\|\nabla H\|_{C^0(\overline\Omega)},
 \label{eqn:thin-layer-X}
\end{equation}
be the Banach space of admissible $C^1$ functions. Let $\mathcal Z_{\mathrm b}=C^0(\Gamma_D)\times C^0(\Gamma_N)$ be the Banach trace space in which the common boundary residual is well-defined, and set $\mathcal Y=H^{-1}(\Omega)\times\mathcal Z_{\mathrm b}$,
and $\mathcal Z_{\mathrm b}$ contains the two common boundary residuals. We assume the boundary $\Gamma_D$ and $\Gamma_N$ are $C^{1,1}$ in Section \ref{sec:notations and assumptions}, so the normal derivative of a $C^1$ function is well-defined on $\Gamma_N$.

Define the nonlinear boundary-value residual
\begin{equation}
\begin{aligned}
 \mathcal F:\mathcal X\times\mathbb R&\longrightarrow \mathcal Y,\\
 \mathcal F(H,\eta)
 &=\left(
 \mathcal C_0(H)+\eta\widehat{\mathcal C}_{\tau}(H),
 \ \mathcal B(H)
 \right).
\end{aligned}
\label{eqn:thin-layer-residual}
\end{equation}
Here $\mathcal B(H)$ denotes the common boundary residual, 
\begin{equation*}
 \mathcal B(H)=\left(H|_{\Gamma_D}-H_b,
 \left.a(H)\partial_nH\right|_{\Gamma_N}-f\right),
\end{equation*}
with the corresponding realization in $\mathcal Z_{\mathrm b}$. The same $\mathcal B$ is used for every $\eta$, so the two problems have identical boundary data and boundary conditions.
The nondimensional operators appearing here have the explicit forms
\begin{equation}
\begin{aligned}
 \mathcal C_0(H)
 &=\partial_Y\!\left(a(H)H_Y\right)
 +\partial_Y\!\left(b(H)K_Y\right)
 -\nabla_{X,Y,Z}\!\cdot\left(\rho\mathbf V H\right),\\
 \widehat{\mathcal C}_{\tau}(H)
 &=\partial_X\!\left(a(H)H_X\right)
   +\partial_Z\!\left(a(H)H_Z\right)
 +\partial_X\!\left(b(H)K_X\right)
   +\partial_Z\!\left(b(H)K_Z\right).
\end{aligned}
\label{eqn:thin-layer-nondimensional-operators}
\end{equation}
The coefficients and prescribed fields above are nondimensional. Writing their spatial dependence explicitly,
\begin{equation*}
 a,b\in \operatorname{Lip}_{\boldsymbol{x}}C^1_H,\qquad
 \rho\mathbf V\in L^\infty(\Omega)^3,\qquad K\in C^1(\overline\Omega),
\end{equation*}
where $a$ and $b$ are at least Lipschitz continuous in $\boldsymbol{x}$ uniformly, and $C^1$ with respect to $H$. In addition, $a$, $b$, $a_H=\partial a/ \partial H$, and $b_H=\partial b/ \partial H$ are continuous and bounded near the range of $H_1$, which is the solution of \eqref{eqn:compr_lam_bl}. 
If $\mathcal B$ is a $C^1$ map into $\mathcal Z_{\mathrm b}$ near $H_1$, composition and multiplication then imply that $\mathcal F:\mathcal X\times\mathbb R\to \mathcal Y$ is $C^1$ in a neighborhood of $(H_1,0)$.

Suppose an operator can be written in divergence form as $\mathcal C(H)=\nabla\cdot\mathbf q(H,\nabla H)$, with the divergence understood distributionally, the Fr\'echet derivative of $\mathcal C$ can be formally written as
\begin{equation}
\begin{aligned}
 D\mathcal C(H)h
 &=\nabla\cdot\left[D_H\mathbf q(H,\nabla H)h
 +D_{\nabla H}\mathbf q(H,\nabla H)\nabla h\right].
\end{aligned}
\label{eqn:thin-layer-chain-rule}
\end{equation}
Where $D_H$ presents the derivative corresponding to $H$, and $h$ is the test function in space $\mathcal X$.

The full Fr\'echet derivative of the residual is therefore
\begin{equation}
\begin{aligned}
 D_H\mathcal F(H,\eta)h
 =\big(&D\mathcal C_0(H)h
       +\eta D\widehat{\mathcal C}_{\tau}(H)h,
       \ D\mathcal B(H)h\big).
\end{aligned}
\label{eqn:thin-layer-frechet-derivative}
\end{equation}
The derivative with respect to the perturbation parameter is
\begin{equation}
 D_\eta\mathcal F(H,\eta)
 =\big(\widehat{\mathcal C}_{\tau}(H),0\big).
 \label{eqn:thin-layer-eta-derivative}
\end{equation}

\noindent\textbf{Local stability assumption:}
Let $H_1\in \mathcal X$ satisfy $\mathcal F(H_1,0)=0$. We assume that the linearized constrained operator
\begin{equation}
 \mathcal L:=D_H\mathcal F(H_1,0):\mathcal X \longrightarrow \mathcal Y
 \label{eqn:thin-layer-linearized-operator}
\end{equation}
is an isomorphism with a bounded inverse $\mathcal L^{-1}:\mathcal Y\to \mathcal X$, or at least valid in some subspace of $\mathcal X$ that contains the physically admissible functions.
The explicit expression for $\mathcal L$ is
\begin{equation}
	\mathcal L h
	=\partial_Y\!\left(a(H_1)h_Y+a_H(H_1)\partial_Y H_1 h\right)
	+\partial_Y\!\left(b_H(H_1)K_Y h\right)
	-\nabla_{X,Y,Z}\!\cdot\left(\rho\mathbf V h\right).	 
	\label{eqn:L_operator}
\end{equation}
Then we have following stability theorem.

\begin{theorem}[Thin-layer asymptotic equivalence]
\label{th:thin-layer}
Under the local formulation, mapping assumptions, and local stability assumption above, there exist $\eta_0>0$ and a unique $C^1$ solution branch $H(\eta)$ in a neighborhood of $H_1$ in $\mathcal X$, for $|\eta|<\eta_0$, such that
\begin{equation}
 \mathcal F(H(\eta),\eta)=0,
 \qquad H(0)=H_1.
 \label{eqn:thin-layer-implicit-branch}
\end{equation}
Moreover,
\begin{equation}
 \|H(\eta)-H_1\|_{C^1(\overline\Omega)}\leq C|\eta|.
 \label{eqn:thin-layer-error}
\end{equation}
Consequently, taking $0<\eta=\varepsilon^2<\eta_0$, the local solution $H_2=H(\varepsilon^2)$ of the uniformly elliptic problem with the same constraints satisfies
\begin{equation}
 \|H_2-H_1\|_{C^1(\overline\Omega)}=O(\varepsilon^2).
 \label{eqn:thin-layer-final-error}
\end{equation}
Thus $H_2$ and $H_1$ have the same leading-order. 
\end{theorem}

\noindent\textbf{Proof.}
By hypothesis, $\mathcal F(H_1,0)=0$, the residual is $C^1$ on a neighborhood of $(H_1,0)$ in the specified Banach spaces, and $D_H\mathcal F(H_1,0)=\mathcal L$ has a bounded inverse. The Banach-space implicit-function theorem \cite{border2013notes} therefore gives $\eta_0>0$ and a unique local $C^1$ branch satisfying \eqref{eqn:thin-layer-implicit-branch}.

Differentiating $\mathcal F(H(\eta),\eta)=0$ with respect to $\eta$ gives
\begin{equation}
 D_H\mathcal F(H(\eta),\eta)H'(\eta)
 +D_\eta\mathcal F(H(\eta),\eta)=0.
 \label{eqn:thin-layer-differentiated-equation}
\end{equation}
For sufficiently small $|\eta|$, continuity and invertibility at $(H_1,0)$ imply that $D_H\mathcal F(H(\eta),\eta)$ remains invertible with uniformly bounded inverse. Therefore,
\begin{equation}
 H'(\eta)=-[D_H\mathcal F(H(\eta),\eta)]^{-1}
 \big(\widehat{\mathcal C}_{\tau}(H(\eta)),0\big),
 \label{eqn:thin-layer-branch-derivative}
\end{equation}
and $\|H'(\eta)\|_{\mathcal X}\leq C$ on a sufficiently small interval around zero. The fundamental theorem of calculus now gives
\begin{equation}
 H(\eta)-H_1=\int_0^\eta H'(s)\,\mathrm ds,
 \qquad
 \|H(\eta)-H_1\|_{\mathcal X}\leq C|\eta|,
 \label{eqn:thin-layer-integral-estimate}
\end{equation}
This proves \eqref{eqn:thin-layer-error}.
Finally, setting $\eta=\varepsilon^2$ proves \eqref{eqn:thin-layer-final-error}. $\hfill\square$

\begin{remark}
	While the uniqueness of \eqref{eqn:compr_bl_div} does not ensure that of \eqref{eqn:compr_lam_bl}, it leads to a stronger conclusion. The solution to \eqref{eqn:compr_bl_div} deviates negligibly from that of \eqref{eqn:compr_lam_bl} under the above assumptions. Since \eqref{eqn:compr_lam_bl} possesses a particular total enthalpy solution with a quadratic temperature–velocity profile, the solution to \eqref{eqn:compr_bl_div} approximates this relation up to a small error. Due to the uniqueness of \eqref{eqn:compr_bl_div}, all solutions of \eqref{eqn:compr_lam_bl} differ by small perturbations and share the same quadratic property, provided that $\|H'(\eta)\|_{\mathcal X}$ is uniformly bounded independent of the solutions. This holds significant engineering value.
\end{remark}

\noindent\textbf{Discussion of Local stability assumption:} 
Local stability assumption is a strong assumption and risks failing to hold since $\mathcal C_0$ is degenerated at first glance. 
Nevertheless, there remain several theories and techniques that hold considerable promise for establishing the bounded inverse of the operator $\mathcal{L}$, such as the theory of degenerate equations \cite{ivanov1984quasilinear,oleinik2012second} and that of hypoelliptic equations \cite{hormander1955theory}. However, this is not trivial and requires case-by-case analysis, let alone the corner regularity issues associated with the mixed boundary conditions in this case. Moreover, a rigorous proof of the bounded invertibility of $\mathcal{L}$ involves numerous sophisticated techniques and theories, such as the theory of anisotropic Sobolev spaces and regularity analysis in anisotropic spaces, all of which lie beyond the scope of the present work.
Furthermore, our primary goal is to analyze the asymptotic properties of \eqref{eqn:compr_lam_bl} and \eqref{eqn:compr_bl_div}, 
hence, we adopt the Local stability assumption without proof in this paper, leaving a detailed justification to future studies.

The other approaches, such as the singular perturbation method \cite{johnson2005singular}, also rely on the bounded inverse of the degenerate operator $\mathcal{C}_0$ at $H_1$, and thus cannot circumvent the above difficulty. Another more natural idea is to employ the implicit function theorem in a neighborhood of the solution to \eqref{eqn:compr_bl_div}. Since \eqref{eqn:compr_bl_div} is uniformly elliptic, the idea might seem to bypass the degeneracy issue. However, this is not the case. Indeed, we define a new non-dimensional operator
\begin{equation*}
	\widetilde {\mathcal C}_0(H)
		 =\nabla_{X,Y,Z}\!\cdot\left(a(H)\nabla_{X,Y,Z}H \right)
		   +\nabla_{X,Y,Z}\!\cdot\left(b(H)\nabla_{X,Y,Z}K\right)\\
		   -\nabla_{X,Y,Z}\!\cdot\left(\rho\mathbf V H\right),\\
	\label{eqn:nondimensional-operators}
\end{equation*}
then \eqref{eqn:compr_lam_bl} takes the form of $\widetilde {\mathcal C}_0(H)-\eta\widehat{\mathcal C}_{\tau}(H)=0$, whereas \eqref{eqn:compr_bl_div} becomes $\widetilde {\mathcal C}_0(H)=0$. Let $\tilde{H}_1$ be the solution of \eqref{eqn:compr_bl_div}, the expression of $\mathcal F$ changes to
\begin{equation*}
	\mathcal F(H,\eta)
	=\left(
	\widetilde {\mathcal C}_0(H)-\eta\widehat{\mathcal C}_{\tau}(H),
	\ \mathcal B(H) \right).
\end{equation*}
Then we get the new expression of $\mathcal L$,
\begin{equation}
\begin{aligned}
	\mathcal L h
	&=\nabla_{X,Y,Z}\!\cdot\left(a(\tilde{H}_1)\nabla_{X,Y,Z}h \right)
	+\nabla_{X,Y,Z}\!\cdot\left(a_H(\tilde{H}_1)\nabla_{X,Y,Z}\tilde{H}_1 h\right)\\
	&+\nabla_{X,Y,Z}\!\cdot\left(b_H(\tilde{H}_1)\nabla_{X,Y,Z}K h\right)
	-\nabla_{X,Y,Z}\!\cdot\left(\rho\mathbf V h\right) \\
	&=\nabla\!\cdot\left[a(\tilde{H}_1)\nabla h 
	+ \left( a_H(\tilde{H}_1)\nabla\tilde{H}_1 + b_H(\tilde{H}_1)\nabla K -\rho\mathbf V 
	\right) h
	\right].
\end{aligned} 
	\label{eqn:L_operator_n}
\end{equation}

\eqref{eqn:L_operator_n} is an uniformly elliptic equation, not degenerate. However, according to the standard elliptic PDE theory \cite{evans2022partial}, uniform ellipticity alone can not guarantee the invertibility of the operator $\mathcal{L}$ in \eqref{eqn:L_operator_n}, there needs an additional condition,
\begin{equation*}
	\nabla\!\cdot \left( a_H(\tilde{H}_1)\nabla\tilde{H}_1 + b_H(\tilde{H}_1)\nabla K -\rho\mathbf V 
	\right) \le 0.
\end{equation*}
This condition does not hold naturally, nor does it have a solid physical basis, it can only be imposed artificially. Consequently, the obstacle is not eliminated but merely replaced by another.

In general, the most promising approach to establishing the bounded inverse assumption for the operator $\mathcal{L}$ remains the theory of degenerate equations. However, this lies beyond the scope of the present work, and we will address this issue in future work.
}

{\color{black}
\subsection{Existence of total-enthalpy solution}\label{sec:existence}

In this subsection, we establish existence of the solution in $C^{1,\beta}$ for some $\beta>0$. 
This is achieved by appealing to the Leray--Schauder fixed-point theorem \cite{chen1998second}. The proof comprises five steps. The first four derive a priori bounds that are uniform with respect to the continuation parameter, while the fifth verifies the three hypotheses of the Leray--Schauder theorem and close the existence proof.

The existence argument uses the following assumptions in Section~\ref{sec:notations and assumptions}. The prescribed fields and boundary data have the regularity stated there, $\operatorname{div}(\rho\mathbf V)=0$ in $\Omega$, and $\mathbf V = \mathbf 0$ on $\Gamma_N$. 

Define
\begin{equation}
 a(x,H):=\frac{\mu(x,H)}{Pr(x,H)},
 \quad
 \mathbf g_1(x,H):=\mu(x,H)\left(1-\frac{1}{Pr(x,H)}\right)
 \nabla\left(\frac{u^2}{2}\right).
 \label{eq:existence-data-full}
\end{equation}
Since the velocity is prescribed, the identity $a(u(x),H)=a(x,H)$ holds trivially, which simplifies the subsequent analysis. The same reason applies to $\mathbf g_1(x,H)$.

The constitutive functions are assumed to be continuously differentiable on the relevant range, and
\begin{equation}
	\begin{gathered}
		a(x,H)\geq\lambda>0, \\
		|\mu(x,H)|+|a(x,H)|\leq C(1+|H|^{\tilde{\eta}}), \;1/2\le \tilde{\eta}<1,\; \text{as} \; |H| \rightarrow \infty.
	\end{gathered}
	\label{eq:existence-growth-full}
\end{equation}
For the global $C^{1,\beta}$ estimate, we also impose the mixed-corner conditions described in Section \ref{sec:notations and assumptions}.

\begin{theorem}[Existence of total-enthalpy solutions]
\label{th:existence-full}
Under the assumptions above, and provided every Dirichlet--Neumann junction has interior angle $\omega<\pi/2$ in each transverse two-dimensional section as shown in Fig.~\ref{fig:existence-corner}, the laminar problem \eqref{eqn:total_entropy} has a solution $H\in C^{1,\beta}(\overline\Omega)$
for some $0<\beta<1$. The same conclusion holds for the turbulent problem \eqref{eqn:energy_compr_tur_modi} if the total diffusion coefficient satisfies
\begin{equation*}
 \frac{\mu}{Pr}+\frac{\mu_t}{Pr_t}\geq\lambda>0
 \quad\text{in }\Omega,
\end{equation*}
and the corresponding total transport coefficients satisfy the analogous growth and regularity assumptions.
\end{theorem}

\noindent\textbf{Proof.}
\emph{Step 1: conservative formulation, weak formulation, and ellipticity}

The mixed-boundary problem in equation \eqref{eqn:total_entropy} can be written as
\begin{equation}
\begin{cases}
\displaystyle
\operatorname{div}\left[a(x,H)\nabla H+\mathbf g_1(x,H)-\rho\mathbf V H\right]=0
&\text{in }\Omega,\\[0.3em]
H=H_b&\text{on }\Gamma_D,\\[0.3em]
\displaystyle a(x,H)\frac{\partial H}{\partial n}=f
&\text{on }\Gamma_N.
\end{cases}
\label{eq:existence-original-full}
\end{equation}
Since $\nabla(u^2/2)$ is prescribed and bounded, the growth condition gives
\begin{equation}
 |\mathbf g_1(x,H)|\leq C(1+|H|), \; \text{as}\; |H| \rightarrow \infty.
 \label{eq:existence-g1-bound-full}
\end{equation}
Thus we have $\mathbf g_1(x,H)\in L^2(\Omega),\;\text{as }H\in L^2(\Omega)$.

For later use, we introduce the flux
\begin{equation}
 A^i(x,H,\mathbf{\xi})=a(x,H)\xi_i+g_{1i}(x,H)-\rho V_iH,
 \label{eq:existence-flux-full}
\end{equation}
where subscript $i$ denotes the $i$-th component of the vector.
Then \eqref{eq:existence-original-full} can be written as $D_iA^i(x,H,DH)=0$, and its principal derivative satisfies
\begin{equation}
 \frac{\partial A^i}{\partial\xi_j}(x,H,\xi)=a(x,H)\delta_{ij},
 \qquad
 \frac{\partial A^i}{\partial\xi_j}\zeta_i\zeta_j
 =a(x,H)|\zeta|^2\geq\lambda|\zeta|^2,
 \label{eq:existence-ellipticity-full}
\end{equation}
for $\forall\; \xi,\; \zeta \in \mathbb{R}^3$.
Thus the principal part is uniformly elliptic. The weak formulation is, for every $\varphi\in \mathcal{H}_{\Gamma_D}^1(\Omega)$,
\begin{equation}
 \int_\Omega a(x,H)\nabla H\cdot\nabla\varphi\,dx
 =\int_\Omega\rho\mathbf V H\cdot\nabla\varphi\,dx
 -\int_\Omega\mathbf g_1(x,H)\cdot\nabla\varphi\,dx
 +\int_{\Gamma_N}f\varphi\,dS.
 \label{eq:existence-weak-full}
\end{equation}

\emph{Step 2: the uniform $L^\infty$ estimate by Moser iteration \cite{han2016nonlinear}}
\begin{lemma}
\label{lem:existence-moser-full}
Under the assumptions of THEOREM~\ref{th:existence-full}, every weak solution of
\eqref{eq:existence-original-full}, satisfies an $L^\infty(\Omega)$ estimate.
\end{lemma}
\begin{proof}
The related Moser iteration approach is standard; see the Supplementary Material \cite{supp} for details.
\end{proof}

\emph{Step 3: H\"older continuity by a mixed-boundary oscillation estimate \cite{chen1998second}}
\begin{lemma}
\label{lem:existence-degiorgi-full}
Let $H$ be a bounded weak solution under the assumptions of
THEOREM~\ref{th:existence-full}, and each Dirichlet--Neumann junction is not degenerate. Then $H\in C^{0,\alpha}(\overline\Omega)$ for some $\alpha>0$.
\end{lemma}
\begin{proof}
The mixed-boundary oscillation estimate follows from the Caccioppoli inequality
and the relative isoperimetric inequality; see the Supplementary Material
\cite{supp} for details.
\end{proof}

\emph{Step 4: mixed-corner regularity and the global $C^{1,\beta}$ estimate}

This is the step where the geometry of the mixed boundary is essential. The $C^{0,\alpha}$ estimate must be obtained before freezing the coefficient: before Step~3, $a(x,H(x))$ is only bounded and measurable, and its oscillation need not decay under rescaling. After Step~3, $a$ is $C^{0,\gamma}$ in $x$ (assumptions in Section \ref{sec:notations and assumptions}) and locally H\"older in $H$. At a Dirichlet--Neumann junction $P$, set $a_0=a(P,H(P))$. Then
\begin{align}
 |a(x,H(x))-a_0|
 &\leq |a(x,H(x))-a(P,H(x))|\\
 &\quad+|a(P,H(x))-a(P,H(P))|\\
 &\leq C\bigl(|x-P|^\gamma+|x-P|^\alpha\bigr).
 \label{eq:existence-freezing-full}
\end{align}
Thus the coefficient perturbation decays at the junction. In the distributional sense,
\begin{equation}
 -a_0\Delta H
 =\operatorname{div}\{[a(x,H)-a_0]\nabla H\}
 +\operatorname{div}(\mathbf g_1-\rho\mathbf V H).
 \label{eq:existence-frozen-equation-full}
\end{equation}
The first term on the right should be retained as an operator perturbation, and 
\begin{equation*}
 [a(x,H)-a_0]\nabla H\in L^2(\Omega).
\end{equation*}
We define the prescribed flux
\begin{equation}
 \mathbf F_0(x,H)=\mathbf g_1(x,H)-\rho\mathbf V H.
 \label{eq:existence-prescribed-flux-full}
\end{equation}
By the regularity assumptions in Section \ref{sec:notations and assumptions} and the results of step 3, we get that $\mathbf F_0$ belongs to a class of $C^{0,\widetilde\sigma}$. A sufficient condition under the present hypotheses is
\begin{equation}
 \mathbf F_0(\cdot,H(\cdot))\in C^{0,\widetilde\sigma},
 \qquad
 \widetilde\sigma=\min\{\alpha,\sigma_1\}>0,
 \label{eq:existence-flux-holder-full}
\end{equation}
where $\mathbf g_1(\cdot,H(\cdot))\in C^{0,\sigma_1}$.

After localization and freezing, the two-dimensional transverse problem is posed in the wedge
\begin{equation}
 \begin{cases}
 -a_0\Delta H=\mathcal P H+ \operatorname{div} \mathbf F_0&\text{in }\Omega_\omega,\\
 H=H_b&\text{on }\theta=0,\\
 a(x,H)\partial_nH=f&\text{on }\theta=\omega,
 \end{cases}
 \label{eq:existence-wedge-full}
\end{equation}
where
\begin{equation*}
 \mathcal P H=\operatorname{div}\{[a(x,H)-a_0]\nabla H\},
\end{equation*}
and $\Omega_\omega=\{(r,\theta):0<r<r_0,\ 0<\theta<\omega\}$.
The geometry and assignment of the Dirichlet and Neumann sides are shown in Fig.~\ref{fig:existence-corner}.

The prescribed flux is different from this coefficient perturbation: it does not enter the operator pencil and therefore does not change the characteristic exponents. After subtracting $\mathbf F_0(P)$ and incorporating its normal component into a boundary lifting, H\"older continuity gives
\begin{equation*}
	|\mathbf F_0(x)-\mathbf F_0(P)|\leq C|x-P|^{\widetilde\sigma}.
\end{equation*}
After separating regular affine terms and corner modes, the flux-generated remainder belongs to $C^{1,\beta}$ for $0<\beta<\widetilde\sigma$, by the weighted mixed-boundary estimates \cite{grisvard2011elliptic,dauge1988elliptic}.

Let $\eta_0=\min\{\alpha,\gamma\}>0$ and $\tilde{b}(x)=a(x,H(x))-a_0$. Then $|\tilde{b}(x)|\leq C|x-P|^{\eta_0}$. On an annulus of radius $s$ around $P$, rescaling to a fixed annulus gives
\begin{equation}
 |\langle\mathcal P_su,v\rangle|
 \leq Cs^{\eta_0}\|\nabla u\|_{L^2}\|\nabla v\|_{L^2},
 \qquad
 \|\mathcal P_s\|_{\mathcal{H}^1\to \mathcal{H}^{-1}}\leq Cs^{\eta_0}\to0.
 \label{eq:existence-perturbation-norm-full}
\end{equation}
No derivative of $b$ is needed.
Since $\tilde{b}=a(x,H)-a_0$ is H\"older continuous and vanishes at $P$, the perturbation $\mathcal P H=\operatorname{div}(\tilde{b}\nabla H)$ is admissible and does not lower this regularity in the corresponding weighted estimates \cite{grisvard2011elliptic,dauge1988elliptic}. Consequently, the regularity of the frozen principal problem is preserved for the perturbed problem, and it suffices to analyze the regularity of the frozen principal term.

Choose a regular lifting $H_{\rm lift}$ satisfying
\begin{equation}
 H_{\rm lift}=H_b\quad\text{on }\theta=0,
 \qquad
 a_0\partial_nH_{\rm lift}=\frac{a_0}{a(x,H)}f\quad\text{on }\theta=\omega.
 \label{eq:existence-lifting-full}
\end{equation}
For $W=H-H_{\rm lift}$, the local problem becomes
\begin{equation}
 \begin{cases}
 -a_0\Delta W=\mathcal P W+\operatorname{div} \widetilde F_0&\text{in the weighted dual space},\\
 W=0&\text{on }\theta=0,\\
 a_0\partial_nW=0&\text{on }\theta=\omega.
 \end{cases}
 \label{eq:existence-lifted-corner-full}
\end{equation}
Here $\mathcal P W=\operatorname{div}\{[a(x,H)-a_0]\nabla W\}$ and $\widetilde F_0=F_0+a(x,H)\nabla H_{\rm lift}$. Under the assumptions stated in Section \ref{sec:notations and assumptions}, $H_{\rm lift}$ has H\"older continuous derivatives. Consequently, $\widetilde F_0$ is H\"older continuous. The weighted estimates above give, up to the chosen regularity order \cite{grisvard2011elliptic,dauge1988elliptic},
\begin{equation}
 W=H_{\rm part}+H_{\rm sing},
 \qquad
 H=\underbrace{(H_{\rm lift}+H_{\rm part})}_{H_{\rm reg}}
 +H_{\rm sing}.
 \label{eq:existence-corner-decomposition-full}
\end{equation}
Where $H_{\rm part}$ is the particular part generated by the boundary data and $\widetilde F_0$, $H_{\rm reg}$ means the regular part of $H$, while $H_{\rm sing}$ denotes the relatively singular part determined by $\Delta W$ and $\mathcal P W$, which is a finite sum of the principal frozen corner modes plus higher-order perturbative corrections.

To calculate the characteristic exponents of the corner modes, consider $S_\lambda=r^\lambda\phi(\theta)$ for the homogeneous frozen problem. Since
\begin{equation}
 \Delta S_\lambda=r^{\lambda-2}\bigl(\phi''+\lambda^2\phi\bigr)=0,
 \qquad \phi(0)=0,\quad\phi'(\omega)=0,
 \label{eq:existence-corner-pencil-full}
\end{equation}
we have $\phi(\theta)=\sin(\lambda\theta)$ and
\begin{equation}
 \lambda_m=\frac{(2m+1)\pi}{2\omega},
 \qquad
 H_{\rm sing}=\sum_{\lambda_m<q}c_mr^{\lambda_m}\sin(\lambda_m\theta)
 +H_{\rm sing}^{({\rm h.o.})}.
 \label{eq:existence-corner-exponents-full}
\end{equation}
Here $q$ is the chosen non-spectral cutoff within the available regularity range, and $H_{\rm sing}^{({\rm h.o.})}$ denotes the higher-order perturbative corrections. For the leading frozen mode $S_0=r^{\lambda_0}\sin(\lambda_0\theta)$,
\begin{equation}
 |\nabla S_0|=\mathcal{O}(r^{\lambda_0-1}),
 \qquad |D^2S_0|=\mathcal{O}(r^{\lambda_0-2}),
 \qquad \lambda_0=\frac{\pi}{2\omega}.
 \label{eq:existence-corner-orders-full}
\end{equation}
Therefore $\omega<\pi/2$ implies $\lambda_0>1$. Writing $\beta_D$ and $\beta_N$ for the exponents in $H_b\in C^{1,\beta_D}$ and $f\in C^{0,\beta_N}$, every
\begin{equation}
 0<\beta<\min\{\widetilde\sigma,\eta_0,\beta_D,\beta_N,\pi/(2\omega^*)-1\}
 \label{eq:existence-beta-full}
\end{equation}
is admissible for the $C^{1,\beta}$ estimate. At the critical angle $\omega=\pi/2$, $\lambda_0=1$ and resonant $r\log r$ terms may occur unless a compatibility condition is imposed. For $\omega>\pi/2$, the generic leading mode has unbounded gradient. In three dimensions, the same exponents arise from the transverse section of a smooth Dirichlet--Neumann edge; tangential derivatives affect the coefficients but not the leading transverse spectrum. The weighted estimates of Grisvard and Dauge \cite{grisvard2011elliptic,dauge1988elliptic} together with the pure-boundary Schauder estimates \cite{chen1998second} then yield
\begin{equation}
 \|H\|_{C^{1,\beta}(\overline\Omega)}\leq C.
 \label{eq:existence-global-c1beta-full}
\end{equation}

\emph{Step 5: Leray--Schauder fixed-point theorem \cite{chen1998second}}
\begin{lemma}
\label{lem:existence-leray-schauder-full}
Let $X=C^{1,\beta'}(\overline\Omega)$, where $0<\beta'<\beta$. Assuming that the solutions to system \eqref{eq:existence-original-full} satisfy the a priori estimates established in \emph{Steps 2–4}, then the Leray–Schauder fixed-point theorem guarantees the existence of at least one solution to system \eqref{eq:existence-original-full} in $X$.
\end{lemma}
\begin{proof}
The proof is standard; see the Supplementary Material \cite{supp} for details.
\end{proof}

LEMMA~\ref{lem:existence-leray-schauder-full} completes the existence proof, and the comparison principle in the next subsection gives uniqueness in the admissible class. $\hfill\square$
}

\subsection{Uniqueness of total-enthalpy solution}\label{sec:Theory and technology}

The uniqueness of the temperature-velocity relations is determined by the uniqueness of the total enthalpy. Therefore, it is sufficient to validate the uniqueness of the solution to the following total-enthalpy equation:
\begin{equation}
	\begin{cases}		
			&\frac{\partial (\rho u H)}{\partial x} + \frac{\partial (\rho v H)}{\partial y} +
			\frac{\partial (\rho w H)}{\partial z}
			= \nabla \cdot \left( \frac{\mu}{Pr} \nabla H \right) + \nabla \cdot \left[\mu \left(1-\dfrac{1}{Pr} \right) \nabla \left(\frac{u^2}{2}\right) \right],
			\\
			& H |_{\Gamma_D}=H_b, \quad \left. \frac{\mu}{Pr} \frac{\partial H}{\partial n} \middle|_{\Gamma_N} \right.=f,
		\end{cases}
	\label{eqn:total_entropy_v1}
\end{equation}
\begin{remark}
When $Pr=1$ {\color{black} together with an adiabatic wall condition}, the total-enthalpy equation admits a particularly simple solution: the C-B solution \cite{schlichting1961boundary}, given by $H=\mathrm{constant}$. In this paper, we prove that this solution is unique. This solution has inspired numerous widely used temperature–velocity relations, and its uniqueness further strengthens the theory of compressible boundary layers.
\end{remark}

Based on the physically standard assumptions in Section \ref{sec:notations and assumptions}, \eqref{eqn:total_entropy_v1} is a uniformly elliptic quasilinear equation, which can be expressed in the following abstract mathematical form:
\begin{equation}
	\begin{cases}
		& \mathcal{Q} H= \text{div} \; \mathbf{A}(\mathbf{x},H,DH)=0, \\
		& H |_{\Gamma_D}=H_b, \quad \frac{\mu}{Pr} \frac{\partial H}{\partial n} \arrowvert_{\Gamma_N}=f,
	\end{cases}
	\label{eq:math_entropy}
\end{equation}
where $\mathbf{x}=(x,y,z)$ is the position vector, $DH=\nabla H$ is the gradient of $H$, and $\mathbf{A}(\mathbf{x},H,DH)=\{A^j\}^3_{j=1}$ is a vector field defined as:
\begin{equation}
	A^j= \frac{\mu}{Pr} \frac{\partial H}{\partial x_j} -\rho v^j H + \mu \left(1-\frac{1}{Pr}\right) \frac{\partial}{\partial x_j} \left(\frac{u^2}{2}\right),
	\label{eqn:Aj}
\end{equation}
where $x_j=x,y,z$ and $v^j=u,v,w$ for $j=1,2,3$. 
The weak formulation of \eqref{eq:math_entropy} is defined by
\begin{equation}
	\left(\mathcal{Q}H,\varphi \right)
	= \int_{\Omega} \varphi \, \nabla \cdot \mathbf{A} \, \mathrm{d}\mathbf{x}
	= -\int_{\Omega} A^j D_j \varphi \, \mathrm{d}\mathbf{x}
	+ \int_{\Gamma_N} f \varphi \, \mathrm{d}\mathbf{s}
	= 0,
	\label{eq:Qj}
\end{equation}
for all $\varphi \in \mathcal{H}_{\Gamma_D}^1(\Omega)$.
The volume integrand $A^j \cdot D_j \varphi=\sum_{j=1}^{3} A^j \cdot D_j \varphi$ is computed using the Einstein summation convention, where $D_j= \partial / \partial x_j$.

To establish the uniqueness of the solution to \eqref{eq:math_entropy}, we present THEOREM~\ref{th:comparison}, which applies to uniformly quasilinear elliptic equations subject to either pure Dirichlet or mixed Dirichlet--Neumann boundary conditions. For the case of purely Dirichlet boundary conditions, the reader is referred to \cite{gilbarg1977elliptic}. Under the regularity assumptions outlined in Section~\ref{sec:notations and assumptions}, {\color{black} the prescribed fields are assumed to be Lipschitz continuous, whereas the velocity fields are required to be of class $C^{1,\beta}$. Note that the Lipschitz regularity of the velocity is sufficient for the uniqueness proof, and the additional $C^{1,\beta}$ assumption is imposed to ensure existence. The dynamic viscosity and the Prandtl number are continuously differentiable with respect to the velocity and the total enthalpy to the first order}. Therefore, all conditions of the theorem are satisfied.
\begin{theorem}[Comparison Principle] 
	Let $\Omega \subset \mathbb{R}^3$ be bounded and its boundary is sufficiently smooth. Let $H_1, H_2 \in C^1(\bar{\Omega})$ satisfy $\mathcal{Q} H_1 \ge 0$, $\mathcal{Q} H_2 \le 0$ in $\Omega$, $H_1 \le H_2$ on $\Gamma_D$, and $\frac{\mu_1}{Pr_1} \frac{\partial H_1}{\partial n} \le \frac{\mu_2}{Pr_2} \frac{\partial H_2}{\partial n}$ on $\Gamma_N$, 
	where $\mu_1=\mu ( u, H_1)$, $Pr_1=Pr ( u, H_1)$, $\mu_2=\mu( u, H_2)$, and $Pr_2=Pr ( u, H_2)$. 
	If $\mathbf{A}$ is continuously differentiable with respect to the variables $H$ and $DH$ in $\mathbb{R} \times \mathbb{R}^3$, 
	and the operator $\mathcal{Q}$ is elliptic in $\Omega$, then $H_1 \le H_2$ in $\Omega$.
	\label{th:comparison}
\end{theorem}
$\mathbf{Proof:} \:$
Define
\begin{equation*}
	\begin{aligned}
		&w = H_1 - H_2, \\
		&H_t = t H_1 + (1 - t) H_2, \quad 0 \leq t \leq 1, \\
		&a^{ij}(\mathbf{x}) = \int_{0}^{1} D_{q_j} A^i(\mathbf{x}, H_t, DH_t) \; \mathrm{d}t, \\
		&b^i(\mathbf{x}) = \int_{0}^{1} D_H A^i(\mathbf{x}, H_t, DH_t) \; \mathrm{d}t,
	\end{aligned}
\end{equation*} 	
where $q_j=D_jH$. Then we have
\begin{equation}
	\begin{aligned}
		0 & \geq \left( \mathcal{Q} H_2, \varphi \right)  - \left(\mathcal{Q}H_1, \varphi \right) \\
		& = \int_{\Omega} \big(\mathbf{A}(\mathbf{x}, H_1, DH_1) - \mathbf{A}(\mathbf{x}, H_2, DH_2)\big) \cdot D\varphi  \; \mathrm{d} \mathbf{x} \\
		& \quad - \int_{\Gamma_N} \left(\frac{\mu_1}{Pr_1} \frac{\partial H_1}{\partial n} - \frac{\mu_2}{Pr_2} \frac{\partial H_2}{\partial n}\right) \varphi \; \mathrm{d} \mathbf{s} \\
		& \ge \int_{\Omega} \big(a^{ij}(x)D_jw + b^i(x)w\big)D_i\varphi \; \mathrm{d} \mathbf{x},
	\end{aligned}
	\label{eq:Q1-Q2}
\end{equation}
for all non-negative $\varphi \in \mathcal{H}_{\Gamma_D}^1(\Omega)$, with Einstein summation convention. 

Based on the Lipschitz continuity of all physical variables, and the assumptions of $\mu,Pr$, the operator $\mathcal{Q}$ is elliptic and there exist positive constants $\lambda, \Lambda$ such that
\begin{equation}
	\begin{aligned}
		&a^{ij}(\mathbf{x}) \xi_i \xi_j \geq \lambda |\xi|^2, \quad \forall \xi \in \mathbb{R}^3, \; \forall \, \mathbf{x} \in \Omega,\\
		&|a^{ij}|, \; |b| \leq \Lambda \text{ in } \Omega.
	\end{aligned}
\end{equation}
For $\epsilon >0$, we define
\begin{equation*}
	\varphi = \frac{w^+}{w^+ + \epsilon} \in \mathcal{H}_{\Gamma_D}^1(\Omega),
\end{equation*}
where $w^+= \max (w,0)$, and substitute into \eqref{eq:Q1-Q2} to obtain
\begin{equation*}
	\begin{aligned}
		\lambda \int_{\Omega} \left| D \log \left( 1 + \frac{w^+}{\epsilon} \right) \right|^2 \mathrm{d} \mathbf{x} 
		&\leq \int_{\Omega} \frac{a^{ij}(x)D_i w^+ D_j w^+}{(w^+ + \epsilon)^2} \mathrm{d} \mathbf{x} \\
		&\leq \int_{\Omega} \frac{\left| b^i w D_i w^+ \right|}{(w^+ + \epsilon)^2} \mathrm{d} \mathbf{x} \\
		&\leq \Lambda \int_{\Omega} \frac{w^+ \left| D w^+ \right|}{(w^+ + \epsilon)^2} \mathrm{d} \mathbf{x}.		
	\end{aligned}
\end{equation*}
Subsequently, we have
\begin{equation*}
	\begin{aligned}
		\lambda \int_{\Omega} \left| D \log \left( 1 + \frac{w^+}{\epsilon} \right) \right|^2 \mathrm{d} \mathbf{x} 
		&\leq \Lambda \int_{\Omega} \frac{w^+ \left| D w^+ \right|}{(w^+ + \epsilon)^2} \ \mathrm{d} \mathbf{x} \\		
		&\leq \Lambda \int_{\Omega} \frac{w^+}{w^+ + \epsilon} \left| D \log \left( 1 + \frac{w^+}{\epsilon} \right) \right| \ \mathrm{d} \mathbf{x} \\		
		&\leq \Lambda \int_{\Omega} \left| D \log \left( 1 + \frac{w^+}{\epsilon} \right) \right| \ \mathrm{d} \mathbf{x}.
	\end{aligned}
\end{equation*}
Using Hölder's inequality \cite{evans2022partial},
\begin{equation*}
	\int_{\Omega} \left| D \log \left( 1 + \frac{w^+}{\epsilon} \right) \right| \mathrm{d} \mathbf{x} \leq \| D \log \left( 1 + \frac{w^+}{\epsilon} \right) \|_{L^2} |\Omega|^{1/2},
\end{equation*}
then we have
\begin{equation*}
	\int_{\Omega} \left| D \log \left( 1 + \frac{w^+}{\epsilon} \right) \right|^2 \mathrm{d} \mathbf{x} \leq \left( \frac{\Lambda}{\lambda} \right)^2 |\Omega|,
\end{equation*}
where $|\Omega|$ is the measurement of $\Omega$.

Poincaré's inequality (see details in Appendix \ref{sec:appB}) yields
\begin{equation}
	\int_{\Omega} \left| \log \left( 1 + \frac{w^+}{\epsilon} \right) \right|^2 \mathrm{d} \mathbf{x} \leq C(n, \lambda, \Lambda, |\Omega|),
\end{equation}
where $n$ denotes the space dimension.
Letting $\epsilon \to 0$, we see that $w^+$ must vanish in $\Omega$, i.e., $w \leq 0$ in $\Omega$.
\hfill $\square$

{\color{black}THEOREM~\ref{th:comparison} guarantees the uniqueness of solution to \eqref{eq:math_entropy}. For two different solutions, $H_1$ and $H_2$, we have $\mathcal{Q} H_1= \mathcal{Q} H_2= 0$ in $\Omega$, $H_1 = H_2$ on $\Gamma_D$, and $\frac{\mu_1}{Pr_1} \frac{\partial H_1}{\partial n} = \frac{\mu_2}{Pr_2} \frac{\partial H_2}{\partial n}$ on $\Gamma_N$. Thus, $H_1 \le H_2$ and $H_1 \ge H_2$, which implies $H_1=H_2$. Therefore, we conclude that once the density and velocity fields are determined, the total enthalpy $H$ is uniquely determined, and consequently, the temperature-velocity relation is also uniquely defined.}

\section{Compressible turbulent boundary layer}\label{sec:Turbulent case}
In this section, we present the uniqueness of mean temperature–velocity relations for compressible turbulent boundary layers, over both flat and curved surfaces.

\subsection{Mathematical assumptions}\label{sec:turbulent assumptions}

\begin{itemize}
	\item {\color{black}All prescribed mean fields are Lipschitz continuous, except for the mean velocity, which belongs to the higher regularity class $C^{1,\alpha}(\overline\Omega)$ (for uniqueness, Lipschitz is enough), and the corresponding boundary data satisfy the regularity assumed in Section \ref{sec:notations and assumptions}.}
	\item The eddy viscosity $\mu_t=\mu_t(\mu,\bar{\rho},d,\nabla \bar{u}) \ge 0$ and the turbulent Prandtl number $Pr_t=Pr_t(\bar{u},\bar{H})>0$ are {\color{black} continuously differentiable on the physical mean fields}. Here, $d(x,y,z)$ denotes the distance to the nearest wall.
	\item {\color{black}The total diffusion coefficient satisfies $\mu/Pr+\mu_t/Pr_t\geq\lambda>0$ throughout the domain and $|\mu+\mu_t|+\left|\frac{\mu}{Pr}+\frac{\mu_t}{Pr_t}\right|
		\leq C(1+|\bar{H}|^{\tilde{\eta}}), \; 1/2 \le \tilde{\eta} <1 \; \text{as} \; |\bar{H}| \rightarrow \infty$.}
	
\end{itemize}

\subsection{Flat plate case}\label{sec:Flat plate case}
The original Reynolds-averaged energy equation of compressible turbulent boundary layer over a flat plate is
\begin{equation} 
	\begin{cases}
		& \dfrac{\partial \left(\overline{\rho u} \bar{H}\right)}{\partial x} + \dfrac{\partial \left(\overline{\rho v} \bar{H}\right)}{\partial y} +
		\dfrac{\partial \left(\overline{\rho w} \bar{H}\right)}{\partial z}= \dfrac{\partial R }{\partial y},
		\\
		& \bar{H} |_{\Gamma_D}=\bar{H}_b, \quad \left. \left(\dfrac{\mu}{Pr}+\dfrac{\mu_t}{Pr_t}\right) \dfrac{\partial \bar{H}}{\partial n} \middle|_{\Gamma_N} \right.=f,
	\end{cases}
	\label{eqn:energy_compr_tur_orig}
\end{equation}
where $R(\mu,\mu_t,Pr,Pr_t,\bar{H})$ is defined as
\begin{equation*} 
	R=\left(\frac{\mu}{Pr}+\frac{\mu_t}{Pr_t}\right) \frac{\partial \bar{H}}{\partial y} + \left(\mu \left(1-\frac{1}{Pr}\right)+\mu_t \left(1-\frac{1}{Pr_t}\right)\right)  \frac{\partial }{\partial y} \left(\frac{\bar{u}^2}{2}\right).		
	\label{eqn:R_def}
\end{equation*}

Similar to the laminar case, the equation is modified to
\begin{equation} 
	\begin{cases}
		& \dfrac{\partial \left(\overline{\rho u} \bar{H}\right)}{\partial x} + \dfrac{\partial \left(\overline{\rho v} \bar{H}\right)}{\partial y} +
		\dfrac{\partial \left(\overline{\rho w} \bar{H}\right)}{\partial z}= \nabla \cdot \hat{\mathbf{R}}, \\
		& \bar{H} |_{\Gamma_D}=\bar{H}_b, \quad \left. \left(\dfrac{\mu}{Pr}+\dfrac{\mu_t}{Pr_t}\right) \dfrac{\partial \bar{H}}{\partial n} \middle|_{\Gamma_N} \right.=f,
	\end{cases}
	\label{eqn:energy_compr_tur_modi}
\end{equation}
where $\hat{\mathbf{R}}(\mu,\mu_t,Pr,Pr_t,\bar{H})$ is defined as
\begin{equation*} 
	\hat{\mathbf{R}}=\left(\frac{\mu}{Pr}+\frac{\mu_t}{Pr_t}\right) \nabla \bar{H} + \left(\mu \left(1-\frac{1}{Pr}\right)+\mu_t \left(1-\frac{1}{Pr_t}\right)\right)  \nabla \left(\frac{\bar{u}^2}{2}\right).
	\label{eqn:R_def_hat}
\end{equation*}
This modification preserves the structural similarity between the momentum and energy equations, provided the same adjustment is applied to both. As a result, the generalized Reynolds analogy (GRA) \cite{zhang2014generalized} remains valid for the modified system, and the temperature–velocity relation in \eqref{eqn:GRA} is retained.

Based on the assumptions in Section \ref{sec:turbulent assumptions}, 
\eqref{eqn:energy_compr_tur_modi} is uniformly elliptic. 
The $A^j$ term of \eqref{eqn:energy_compr_tur_modi} is defined as
\begin{equation}
	\begin{split}
		A^j &= \left(\frac{\mu}{Pr} + \frac{\mu_t}{Pr_t}\right) \frac{\partial \bar{H}}{\partial x_j} - \overline{\rho v^j} \bar{H} \\
		& \quad + \left(\mu \left(1-\frac{1}{Pr}\right) + \mu_t \left(1-\frac{1}{Pr_t}\right)\right) \frac{\partial}{\partial x_j} \left(\frac{\bar{u}^2}{2}\right).
	\end{split}
	\label{eqn:Aj_tur}
\end{equation}
Under the regularity assumptions for all physical variables in Section \ref{sec:turbulent assumptions}, $A^j$ is continuously differentiable with respect to $\bar{H}$ and gradient components $\{ \partial \bar{H}/\partial x_j \}_{j=1}^3$ over the domain $\bar{\Omega} \times \mathbb{R} \times \mathbb{R}^3$.
{\color{black}According to THEOREM~\ref{th:comparison}, the solution $\bar{H}$ to \eqref{eqn:energy_compr_tur_modi} is unique, which in turn ensures the uniqueness of the mean temperature–velocity relation. 
Moreover, the existence of such solution $\bar H$ is guaranteed by THEOREM \ref{th:existence-full}, the regularity assumptions in Section \ref{sec:turbulent assumptions} and the mixed-corner conditions in Section \ref{sec:notations and assumptions}.
In addition, this analysis is also valid for the Favre-averaged energy equation, as the Reynolds- and Favre-averaged energy equations share the same mathematical structure \cite{wilcox1998turbulence}.}

\subsection{Orthogonal curvilinear case}\label{sec:orthogonal curvilinear}
\begin{figure}[htbp!]
	\centering
	\includegraphics[width=0.6\textwidth]{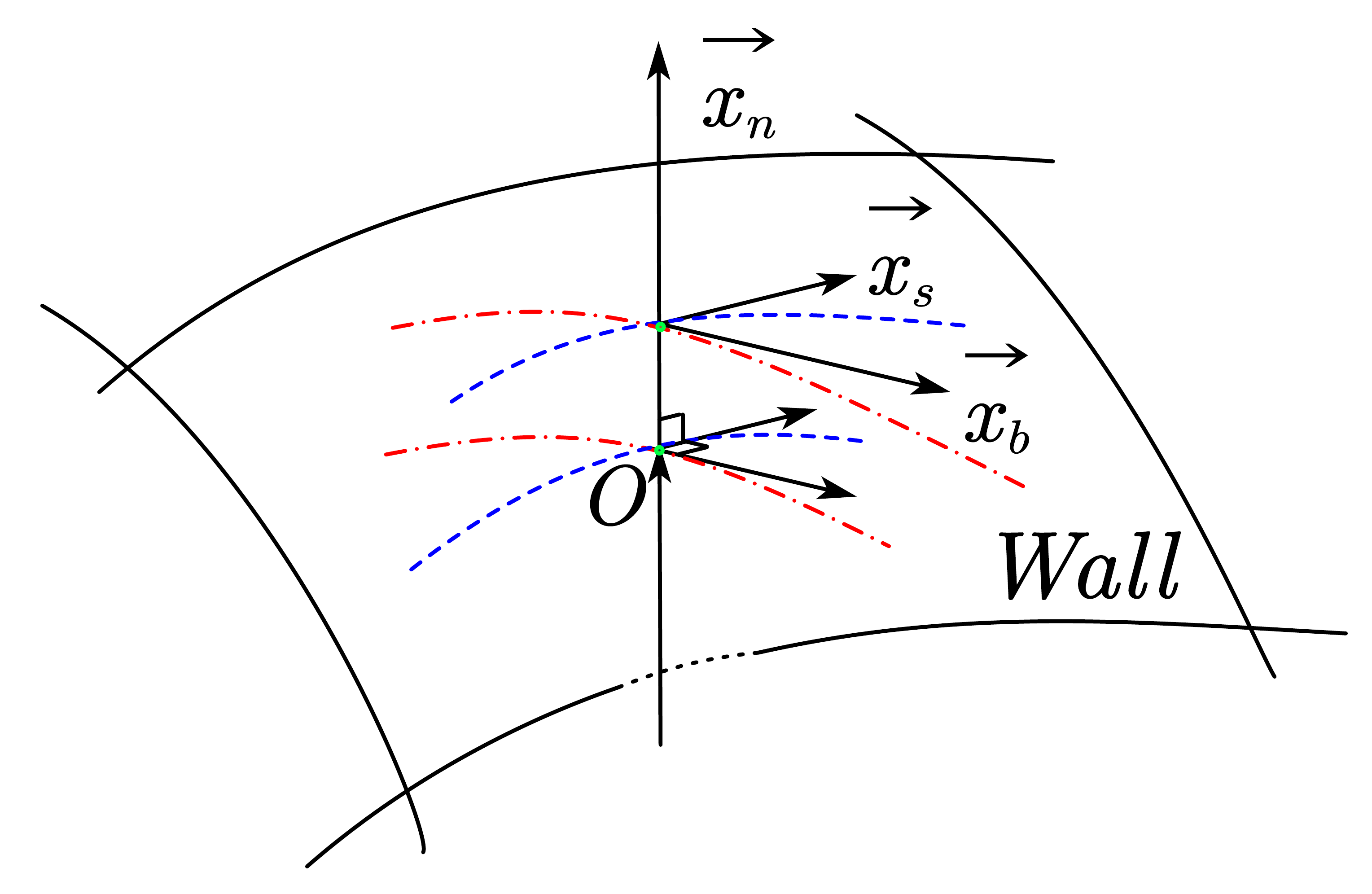}
	\caption{{\color{black} The orthogonal curvilinear coordinates}.}
	\label{fig:Orthogonal_movable frame}
\end{figure}

In this subsection, we discuss the uniqueness of the solution to the Reynolds-averaged total-enthalpy equation for compressible turbulent boundary layers, formulated in an orthogonal curvilinear coordinate system. The system is defined by the coordinates $(x_s, x_n, x_b)$, where $x_s$ denotes the streamwise direction, $x_n$ the wall-normal direction, and $x_b$ the binormal direction obtained from the cross product $\vec{x}_b = \vec{x}_s \times \vec{x}_n$. A detailed illustration of this coordinate system is provided in Fig. \ref{fig:Orthogonal_movable frame}.

According to the Supplementary Material \cite{supp}, when the wall-curvature radius is much larger than the boundary-layer thickness, the Reynolds-averaged total-enthalpy equation in an orthogonal curvilinear coordinate system can be written as:
\begin{equation}
	\nabla_j  \left( \overline{\rho v^j} \bar{H}\right) = 
	\frac{\partial R_T}{\partial x_n},
	\label{eqn:total_entropy_curv}
\end{equation}
where $R_T(\mu,\mu_t,Pr,Pr_t,\bar{H})$ is defined as
\begin{equation*} 
	R_T=\left(\frac{\mu}{Pr}+\frac{\mu_t}{Pr_t}\right) \frac{\partial \bar{H}}{\partial x_n} + \left(\mu \left(1-\frac{1}{Pr}\right)+\mu_t \left(1-\frac{1}{Pr_t}\right)\right)  \frac{\partial }{\partial x_n} \left(\frac{\bar{v}_s^2}{2}\right),		
	\label{eqn:Rn_def}
\end{equation*}
$v^j=v_s,v_n,v_b$ for $j=1,2,3$ is the velocity, and $\nabla_j$ is the $j$-th partial derivative in the curvilinear coordinate system. The detailed expression for $\nabla_j$ is provided in the Supplementary Material \cite{supp}.

Similar to the Cartesian coordinate system, \eqref{eqn:total_entropy_curv} can be modified into divergence form as:
\begin{equation} 
	\nabla_j  \left( \overline{\rho v^j} \bar{H} \right)  = 
	\nabla \cdot \hat{\mathbf{R}}_T,
	\label{eqn:energy_tur_cur_modi}
\end{equation}
where $\hat{\mathbf{R}}_T(\mu,\mu_t,Pr,Pr_t,\bar{H})$ is defined as
\begin{equation*} 
	\hat{\mathbf{R}}_T= \left(\frac{\mu}{Pr}+\frac{\mu_t}{Pr_t}\right) \nabla \bar{H}
	+ \left(\mu \left(1-\frac{1}{Pr}\right)+\mu_t \left(1-\frac{1}{Pr_t}\right)\right) \nabla \left(\frac{\bar{v}_s^2}{2}\right).		
	\label{eqn:Rn_def_hat}
\end{equation*}

Since the operator formulation of the equation is independent of the coordinate system, the weak form definition in this curvilinear coordinate system remains the same as in the Cartesian coordinate system. Consequently, the corresponding $A^j$ becomes:
\begin{equation}
		A^j = \left(\frac{\mu}{Pr} + \frac{\mu_t}{Pr_t}\right) \nabla_j \bar{H} - \overline{\rho v^j} \bar{H}
		+ \left(\mu \left(1-\frac{1}{Pr}\right) + \mu_t \left(1-\frac{1}{Pr_t}\right)\right) 
		\nabla_j \left(\frac{\bar{v}_s^2}{2}\right).
	\label{eqn:Aj_tur_curv}
\end{equation}
By applying the boundary conditions from \eqref{eqn:energy_compr_tur_modi} in conjunction with {\color{black}THEOREMS~\ref{th:existence-full} and \ref{th:comparison}, the regularity assumptions in Section \ref{sec:turbulent assumptions} and the mixed-corner conditions in Section \ref{sec:notations and assumptions}, we conclude that the solution $\bar{H}$ to \eqref{eqn:energy_tur_cur_modi} exists and is unique}. Consequently, the mean temperature–velocity relation in the curvilinear coordinate system is uniquely determined.

\section{{\color{black}The existence and uniqueness theorem}} \label{sec:main uniqueness theorem}

Taken together, all results above lead to the following unified physical theory:
{\color{black}\begin{theorem}[Existence and uniqueness]
	{\color{black}For any steady, compressible boundary layer satisfying the assumptions outlined in Section \ref{sec:notations and assumptions} (laminar) or Section \ref{sec:turbulent assumptions} (turbulent), and subject to either isothermal or heat--flux wall conditions with prescribed outer--edge data, there exists a unique solution to the total--enthalpy equation belonging to $C^{1,\beta}(\overline\Omega)$ for some $\beta>0$. The assertion holds for both laminar and turbulent (Reynolds- or Favre-averaged) formulations and for flat or curved surface geometries. Consequently, the temperature--velocity relation derived from the total--enthalpy solution is also unique.}
	\label{th:enthalpy}
\end{theorem}}

The significance of this existence and uniqueness theorem is as follows.
First, the invariance of THEOREM~\ref{th:enthalpy} under wall boundary conditions and coordinate transformations reveals a universal structural property of compressible boundary layers.
Second, it explains the near-universal quadratic temperature–velocity relations observed in DNS and experiments, and it rationalizes the effectiveness of wall models that rely on relations derived from particular total-enthalpy solutions.
{\color{black} It should be clarified that “near-universal” here refers to uniqueness within each fixed problem: for a given set of prescribed density, velocity fields, wall data, transport coefficients, and geometry, the theorem guarantees a unique relation. Since these inputs vary among real flow configurations, non-equilibrium effects, different thermal wall conditions, finite-domain and curvature effects, modeling uncertainties, and the use of averaged rather than instantaneous fields may yield different members of this family of unique relations. The theorem does not assert that all physical configurations produce one identical profile.}
Third, the theorem resolves a longstanding conceptual ambiguity and provides a rigorous foundation for the use of temperature–velocity relations, thereby strengthening the reliability of numerical simulations that depend on them.

{\color{black}The result also has a direct implication for wall modeling. Commonly used temperature–velocity formulae can be interpreted as approximations to the unique solution associated with the prescribed flow data. Their accuracy can therefore be rigorously assessed by how faithfully they approximate that solution. This provides a mathematical criterion for comparing existing wall models and for designing improved models that more closely represent the unique total-enthalpy solution.} 
Moreover, this work also demonstrates that the well-known Crocco-Busemann relation is no longer merely a particular solution to the energy equation of compressible laminar boundary layers with unity Prandtl number, but its unique solution. 

\section{Conclusion}\label{sec:conclusion}
In this work, we rigorously establish the existence and uniqueness of the total enthalpy in a compressible boundary layer, assuming known density and velocity, using elliptic partial differential equation (PDE) theory. This, in turn, leads to the uniqueness of temperature-velocity relations, which are widely employed in the analysis and modeling of compressible turbulent boundary layers. The theoretical framework applies to both laminar and turbulent boundary layers, under both flat and curved surface geometries. It provides a solid theoretical foundation for the academic and engineering applications of temperature-velocity relations, such as the wall models of compressible turbulent flows.

%
%



\appendix


\section{{\color{black}Poincaré Inequality with mixed boundaries}} \label{sec:appB}


Let $\Omega \subset \mathbb{R}^n$ be a bounded Lipschitz domain with boundary decomposition $\partial\Omega = \Gamma_D \cup \Gamma_N$ satisfying that the measurement of $\Gamma_D$ is positive. Then there exists a constant $C_P > 0$ such that:
\begin{equation}
\|u\|_{L^2(\Omega)} \leq C_P \|\nabla u\|_{L^2(\Omega)}, \quad \forall u \in \mathcal{H}_{\Gamma_D}^1(\Omega).
\label{eq:poincare}
\end{equation}

$\mathbf{Proof:} \:$
We proceed by contradiction. Suppose inequality (\ref{eq:poincare}) does not hold. Then for each positive integer $k \in \mathbb{N}$, there exists $u_k \in \mathcal{H}_{\Gamma_D}^1(\Omega)$ satisfying:
\begin{equation}
\|u_k\|_{L^2(\Omega)} = 1 \quad \text{and} \quad \|\nabla u_k\|_{L^2(\Omega)} < \frac{1}{k}.
\label{eq:sequence}
\end{equation}

First, we derive that $\|u\|_{L^2(\Omega)} = 1$.
From (\ref{eq:sequence}) we have
\begin{equation*}
\|u_k\|_{\mathcal{H}^1(\Omega)}^2 = \|u_k\|_{L^2(\Omega)}^2 + \|\nabla u_k\|_{L^2(\Omega)}^2 < 1 + \frac{1}{k^2} \leq 2.
\end{equation*}
Thus $\{u_k\}$ is bounded in $\mathcal{H}^1(\Omega)$. By Rellich-Kondrachov compact embedding theorem \cite{evans2022partial} ($\Omega$ is bounded Lipschitz), there exists a subsequence (still denoted as $\{u_k\}$) and $u \in L^2(\Omega)$ such that
\begin{equation}
u_k \to u \quad \text{in} \quad L^2(\Omega),
\label{eq:convergence}
\end{equation}
with $\|u\|_{L^2(\Omega)} = \lim_{k \to \infty} \|u_k\|_{L^2(\Omega)} = 1$.

Second, we derive that the weak derivative of $u$ is zero.
From $\|\nabla u_k\|_{L^2(\Omega)} < \frac{1}{k}$, we can get
\begin{equation}
\nabla u_k \to \mathbf{0} \quad \text{in} \quad [L^2(\Omega)]^n,
\label{eq:gradient}
\end{equation}
where $n$ is the space dimension.
For any test function $\phi \in C_c^\infty(\Omega)$ and $i = 1,\dots,n$,
\begin{equation*}
\int_\Omega u \frac{\partial \phi}{\partial x_i}  dx = \lim_{k \to \infty} \int_\Omega u_k \frac{\partial \phi}{\partial x_i}  dx 
= -\lim_{k \to \infty} \int_\Omega \frac{\partial u_k}{\partial x_i} \phi  dx = 0.
\end{equation*}
Thus the weak derivative of $u$ is zero in $\Omega$, meaning that $u$ is constant in $\Omega$.

Third, we show that $u = 0$ almost everywhere on boundary $\Gamma_D$.
From (\ref{eq:convergence}) and (\ref{eq:gradient}), we have
\begin{equation*}
\|u_k - u\|_{\mathcal{H}^1(\Omega)}^2 = \|u_k - u\|_{L^2(\Omega)}^2 + \|\nabla u_k - \nabla u\|_{L^2(\Omega)}^2 \to 0,
\end{equation*}
and thus
\begin{equation}
u_k \to u \quad \text{in} \quad \mathcal{H}^1(\Omega).
\label{eq:H1convergence}
\end{equation}
Based on that fact that the trace operator $\gamma: \mathcal{H}^1(\Omega) \to L^2(\partial\Omega)$ is continuous, and $\gamma(u_k) = 0$ on $\Gamma_D$, we have
\begin{equation}
\gamma(u) = \lim_{k \to \infty} \gamma(u_k) = 0 \quad \text{on} \quad L^2(\Gamma_D).
\label{eq:trace}
\end{equation}
Hence $u = 0$ almost everywhere on $\Gamma_D$.

Finally, we show the contradiction.
According to $\nabla u = \mathbf{0}$, $u$ is constant, and $u = 0$ almost everywhere on boundary $\Gamma_D$, we obtain
\begin{equation*}
u \equiv 0 \quad \text{in} \quad \Omega.
\end{equation*}
However, according to equation (\ref{eq:convergence}) and (\ref{eq:gradient}), we have
\begin{equation*}
\|u\|_{L^2(\Omega)} = 1 \quad \text{contradicts} \quad u \equiv 0 \; \; \text{in} \; \Omega.
\end{equation*}
Therefore, the assumption is false, and Poincaré's inequality holds for mixed Dirichlet-Neumann boundaries when $\Gamma_D$ has positive measure.
\hfill $\square$


\bibliographystyle{siamplain}
\bibliography{references}

\arxivstartsupplement

	\newcommand{\V}{\mathbf{V}}
	\newcommand{\tauT}{\boldsymbol{\tau}}
	\newcommand{\nablaV}{\nabla\mathbf{V}}
	\newcommand{\I}{\mathbf{I}}
	\newcommand{\Srate}{\mathbf{S}}
	\newcommand{\dd}{\mathrm{d}}

\maketitle

\tableofcontents

\section{Steady Total-Enthalpy Equation} \label{sec:Total_Enthalpy}

We begin with the definition of total enthalpy
\begin{equation}\label{eqn:definition-enthalpy}
	H = h + \frac{1}{2}\V \cdot \V,
\end{equation}
where $h=C_pT$ is the static enthalpy, $\V$ is the velocity, $C_p$ is the specific heat capacity at constant pressure, and $T$ is the temperature. The material derivative of the total enthalpy is
\begin{equation}\label{eqn:DHDt}
	\frac{DH}{Dt} = \frac{Dh}{Dt} + \V \cdot \frac{D\V}{Dt},
\end{equation}
where $\frac{D}{Dt} = \frac{\partial}{\partial t} + \V \cdot \nabla$ denotes the material derivative. 
The momentum equation (neglecting body forces) \cite{white2006viscous} is
\begin{equation}\label{eqn:DVDt}
	\frac{D\V}{Dt} = -\frac{1}{\rho}\nabla p + \frac{1}{\rho}\nabla \cdot \tauT,
\end{equation}
where $\rho$ is the density, $p$ is the pressure, and $\boldsymbol{\tau}$ is the viscous stress tensor.
The enthalpy equation (neglecting thermal radiation) \cite{white2006viscous} is
\begin{equation}\label{eqn:DhDt}
	\rho \frac{Dh}{Dt} = \nabla \cdot (k\nabla T) + \Phi + \frac{Dp}{Dt},
\end{equation}
where $k$ is the thermal conductivity, and $\Phi$ is the dissipation function
\begin{equation}\label{eqn:Phi}
	\Phi = \tauT : \nablaV= \nabla \cdot (\tauT \cdot \V) - \V \cdot (\nabla \cdot \tauT).
\end{equation}
Substituting \eqref{eqn:DVDt} to \eqref{eqn:Phi} into \eqref{eqn:DHDt}, we obtain the total-enthalpy equation:
\begin{equation}
	\rho \frac{DH}{Dt} = \nabla \cdot (k\nabla T) + \frac{Dp}{Dt} - \V \cdot \nabla p +\nabla \cdot (\tauT \cdot \V).
\end{equation}

For steady flows, the unsteady term vanishes, i.e., $\frac{\partial}{\partial t}=0$. Thus, the material derivatives of total enthalpy and pressure are reduced to
\begin{equation}
	\dfrac{DH}{Dt} = \V \cdot \nabla H, \quad \dfrac{Dp}{Dt} = \V \cdot \nabla p,
\end{equation}
which leads to the steady total-enthalpy equation
\begin{equation}\label{eqn:steady-total-enthalpy}
	\rho\V \cdot \nabla H = \nabla \cdot (k\nabla T) + \nabla \cdot (\tauT \cdot \V).
\end{equation}
The continuity equation for steady compressible flow is 
\begin{equation}\label{eqn:continuity}
	\nabla \cdot (\rho\V) = 0.
\end{equation}
Substituting \eqref{eqn:continuity} and \eqref{eqn:definition-enthalpy} into \eqref{eqn:steady-total-enthalpy}, we obtain
\begin{equation}
	\nabla \cdot \left(\rho \V H\right) = \nabla \cdot \left(\frac{\mu}{Pr} \nabla H\right) + \nabla \cdot \left[ \tauT \cdot \V - \frac{\mu}{Pr} \nabla\left(\frac{1}{2}\V \cdot \V\right) \right],
	\label{eqn:enthalpy_tau}
\end{equation}
where $Pr = \mu C_p/k$ is the Prandtl number.

Considering the Newtonian fluid with Stokes' hypothesis \cite{white2006viscous}, the viscous stress tensor $\tauT$ can be expressed as
\begin{equation}
	\tauT = 2\mu\Srate - \frac{2}{3} \mu \left(\nabla \cdot \V\right)\I,
	\label{eqn:tauT}
\end{equation}
where the strain rate tensor $\Srate$ is defined as
\begin{equation}
	\Srate = \frac{1}{2}[\nablaV + (\nablaV)^T].
	\label{eqn:Srate}
\end{equation}
Substituting \eqref{eqn:tauT} to \eqref{eqn:enthalpy_tau}, we obtain the following detailed steady toatl-enthalpy equation (with Einstein summation convention):
\begin{equation}
	\begin{split}
		\nabla_j \left( \rho u^j H \right) =& \nabla_j \left(\frac{\mu}{Pr} \nabla_j H\right) - \frac{2}{3} \nabla_j \left(\mu u^j \Theta \right) \\
		&+ \nabla_j \left( \mu \left[ \left(1-\frac{1}{Pr}\right) \nabla_j \left(\frac{\left(u^k \cdot u^k\right)}{2}\right) + u^k \cdot \nabla_k u^j \right] \right),
	\end{split}	
	\label{eqn:enthalpy_tensor}
\end{equation}
where $\{u^j\}^3_{j=1}$ are the velocity components, $\Theta=\nabla_j u^j$ is the divergence of velocity, and $\nabla_j$ is the $j$-th partial derivative in curvilinear coordinate system.
The detailed definition, as given in \cite{do1992riemannian}, is
\begin{equation}
	\nabla_j u^i= \frac{\partial u^i}{\partial x_j}+
	\Gamma_{jk}^i u^k,
	\label{eqn:nabala}
\end{equation}
where $\Gamma_{jk}^i$ is the Christoffel symbol computed by
\begin{equation}
	\Gamma_{jk}^i= \frac{1}{2} g^{kl} \left(\frac{\partial g_{il}}{\partial x_j}+\frac{\partial g_{jl}}{\partial x_i}-\frac{\partial g_{ij}}{\partial x_l}\right),
	\label{eqn:Christoffel}
\end{equation}
where $[g_{ij}]$ and $[g^{ij}]$ are the related metric tensor and inverse metric tensor of the curvilinear coordinate system.

\section{Orthogonal Curvilinear Coordinate System} \label{supp:sec:orthogonal curvilinear}

\begin{figure}[htbp!]
	\centering
	\includegraphics[width=0.6\textwidth]{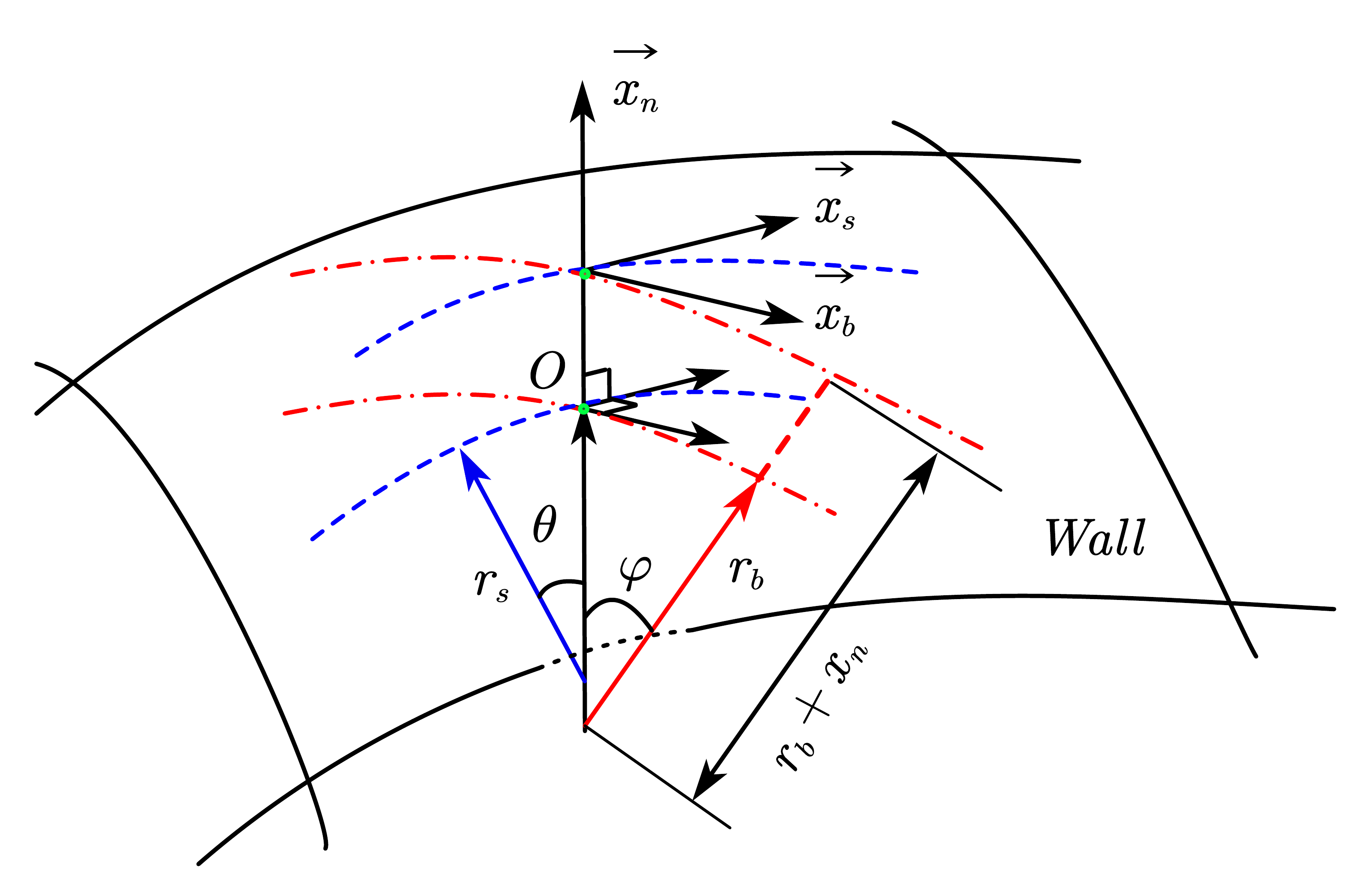}
	\caption{The orthogonal curvilinear coordinates.}
	\label{supp:fig:Orthogonal_movable frame}
\end{figure}

In this section, we introduce the orthogonal curvilinear coordinate system used in the paper. The curvilinear system is defined by the orthogonal coordinates $(x_s, x_n, x_b)$, where $x_s$ denotes the streamwise direction, $x_n$ the wall-normal direction, and $x_b$ the binormal direction  obtained from the cross product $\vec{x}_b = \vec{x}_s \times \vec{x}_n$. A detailed illustration of this coordinate system is provided in Fig. \ref{supp:fig:Orthogonal_movable frame}.

The arc length in this coordinate system is given by
\begin{equation}
	\begin{aligned}
		\dd s^2 &= (r_s+x_n)^2 \dd \theta^2 + \dd x_n^2 +(r_b+x_n)^2 \dd \varphi^2 \\
		&= (1+k_s x_n)^2 \dd x_s^2 + \dd x_n^2 + (1+k_b x_n)^2 \dd x_b^2,
	\end{aligned}		
\end{equation}
where \( r_{s} \) and \( r_{b} \) denote the radii of wall curvature along the \( x_{s} \) and \( x_{b} \) directions, respectively, and 
\( k_{s}(x_{s},x_{b}) = 1/r_{s} \) and \( k_{b}(x_{s},x_{b}) = 1/r_{b} \) are the corresponding curvature fields.
Then the metric tensor $[g_{ij}]_{i,j=1}^3$ and inverse metric tensor $[g^{ij}]_{i,j=1}^3$ are presented as
\begin{equation}
	\begin{aligned}
		&g_{11}=(1+k_s x_n)^2,\; g_{22}=1,\; g_{33}=(1+k_b x_n)^2, \\
		&g_{ij}=0,\; i \ne j, \quad i,j=1,2,3; \\
		&g^{11}=g_{11}^{-1},\; g^{22}=g_{22}^{-1},\; g^{33}=g_{33}^{-1}, \\
		&g^{ij}=0,\; i \ne j, \quad i,j=1,2,3.
	\end{aligned}
	\label{eqn:metric_tensor}
\end{equation}
According to equation \eqref{eqn:Christoffel}, the Christoffel symbols in this system are given by

\begin{equation}
	\begin{alignedat}{4}
		& \Gamma_{11}^1 = \frac{x_n}{1+k_s x_n} \frac{\partial k_s}{\partial x_s}, 
		&\;& \Gamma_{12}^1 = \Gamma_{21}^1 = \frac{k_s}{1+k_s x_n}, 
		&\\
		& \Gamma_{13}^1 = \Gamma_{31}^1 = \frac{x_n}{1+k_s x_n} \frac{\partial k_s}{\partial x_b},
		&\;& \Gamma_{33}^1 = \frac{x_n(1+k_b x_n)}{(1+k_s x_n)^2} \frac{\partial k_b}{\partial x_s},
		&\\
		& \Gamma_{11}^2 = -(1+k_s x_n)k_s,
		&\;& \Gamma_{33}^2 = -(1+k_b x_n)k_b, 
		&\\
		& \Gamma_{11}^3 = -\frac{x_n(1+k_s x_n)}{(1+k_b x_n)^2} \frac{\partial k_s}{\partial x_b},
		&\;& \Gamma_{13}^3 = \Gamma_{31}^3 = \frac{x_n}{1+k_b x_n} \frac{\partial k_b}{\partial x_s}, 
		&\\
		& \Gamma_{23}^3 = \Gamma_{32}^3 = \frac{k_b}{1+k_b x_n},
		&\;& \Gamma_{33}^3 = \frac{x_n}{1+k_b x_n} \frac{\partial k_b}{\partial x_b}, 
		&\\
		& \text{else of } \; \Gamma_{jk}^i = 0, \quad i,j,k=1,2,3. &
	\end{alignedat}
	\label{eqn:orth_Christoffel_symbols_}
\end{equation}

\section{Reynolds-averaged Total-Enthalpy Equation of Compressible \\ Turbulent Boundary Layer in Orthogonal Curvilinear Coordinates} \label{sec:poincare}

In this section, we derive the Reynolds-averaged total-enthalpy equation of turbulent boundary layers in an orthogonal curvilinear coordinate system. 
According to the Reynolds-averaging concept, any physical variable at a given point can be decomposed into a mean component $\bar{(\cdot)}$ and a fluctuating component $(\cdot)’$:
\begin{equation}
	\begin{aligned}
		u^j &= \bar{u}^j + (u^j)', \\
		H &= \bar{H} + H', \\
		\rho &= \overline{\rho} + \rho'.
		\label{eqn:reyd-ave}
	\end{aligned}
\end{equation}
Here, $u^j= v_s, \; v_n, \; v_b$ for $j=1, \; 2, \; 3\;$ represent the velocity components in the $x_s,\; x_n \; x_b$ directions, respectively.

Substituting \eqref{eqn:reyd-ave} into \eqref{eqn:enthalpy_tensor}, we have
\begin{equation}
	\begin{aligned}
		\nabla_j \left( \overline{\rho u^j} \bar{H} \right)
		&= \nabla_j \left(\frac{\mu}{Pr} \nabla_j \bar{H}\right) - \frac{2}{3} \nabla_j \left[\mu ( \bar{u}^j \bar{\Theta} + \overline{\Theta' (u^j)'})\right] \\
		&+\nabla_j \left[\mu (1-\frac{1}{Pr}) \nabla_j (\frac{(\bar{u}^k \cdot \bar{u}^k)+\overline{(u^k)'\cdot (u^k)'}}{2}) \right]\\
		&+ \nabla_j \left[\mu \left(\bar{u}^k \cdot \nabla_k \bar{u}^j + \overline{(u^k)' \cdot \nabla_k (u^j)'}\right) \right] \\
		&+ \nabla_j \left[ -\bar{\rho} \overline{H'(u^j)'}- \bar{u}^j \overline{\rho' H'}- \overline{\rho' H'(u^j)'} \right].
	\end{aligned}
\end{equation}
Here, fluctuations of $\mu$ and $Pr$ are neglected. This approximation is justified because both the viscosity and the Prandtl number vary smoothly with temperature. Since the fluctuating component of temperature is small compared with its Reynolds-averaged value, the corresponding fluctuations in $\mu$ and $Pr$ can be reasonably ignored in the derivation.

According to the Morkovin hypothesis \cite{morkovin1962effects}, which states that the influence of density fluctuations on a turbulent boundary layer is small when $Ma < 5$, we neglect all terms involving $\rho'$. Following boundary-layer theory \cite{schlichting1961boundary} and using the streamwise velocity $\bar{v}_s$ and the reference length $L$ as the characteristic scales, the corresponding order-of-magnitude estimates for the relevant physical quantities are:
\begin{equation}
	\begin{aligned}
		& \bar{\rho},\; \bar{h},\; \bar{H}, \; \bar{v}_s \sim O(1), \\
		& \bar{v}_n,\; \bar{v}_b,\; \sim O(\delta), \; \mu \sim O(\delta^2), \\
		& \frac{\partial}{\partial x_s}, \; \frac{\partial}{\partial x_b} \; \sim O(1), \;
		\frac{\partial}{\partial x_n} \; \sim O(\frac{1}{\delta}),
	\end{aligned}
\end{equation}
where $\delta \ll O(1)$ denotes the thickness of boundary layer.
From boundary-layer theory \cite{schlichting1961boundary}, the Reynolds stress is known to be comparable in magnitude to the viscous shear stress within the boundary layer, i.e.,
\[
-\bar{\rho}\,\overline{v_s'v_n'} \;\sim\; \mu\,\frac{\partial \bar{v}_s}{\partial x_n}.
\]
Similarly, the turbulent heat-transport term $\bar{\rho}\,\overline{h'v_n'}$ has the same order of magnitude. This implies that 
\[
\overline{h'v_n'},\;\overline{v_s'v_n'} \;\sim\; O(\delta).
\]
Accordingly, the order-of-magnitude estimates for the relevant fluctuation-correlation terms are given as follows.
\begin{equation}
	\begin{aligned}
		& \overline{(u^i)'(u^j)'}\; \sim \;
		\begin{cases}
			O(\delta), &\text{{equal to}}\; \overline{v_s'v_n'}, \\
			O(\delta^2), &\text{else},
		\end{cases} \\
		& \overline{h'(u^j)'}\; \sim \;
		\begin{cases}
			O(\delta), &\text{equal to}\; \overline{h'v_n'}, \\
			O(\delta^2), &\text{else}.
		\end{cases}
	\end{aligned}
\end{equation}

Next, we examine the order of magnitude of the geometry-related terms. We assume that the radius of curvature of the wall is much larger than the boundary-layer thickness and that the curvature varies smoothly. Using these assumptions, and combining them with the expressions for the Christoffel symbols in equation~\eqref{eqn:Christoffel}, the resulting order-of-magnitude estimates for the geometric terms are
\begin{equation}
	\begin{aligned}
		& x_n \sim O(\delta),\; k_s \sim O(1),\; k_b \sim  O(1), \\
		& \delta k_s \ll 1,\quad \delta k_b \ll 1,\\ 
		&\frac{\partial k_s}{\partial x_s} \sim O(1),\quad \frac{\partial k_s}{\partial x_b} \sim O(1),\\ &\frac{\partial k_b}{\partial x_s} \sim O(1),\quad \frac{\partial k_b}{\partial x_s} \sim O(1);\\
		& \Gamma_{11}^1 \; \sim O(\delta),\quad
		\Gamma_{12}^1=\Gamma_{21}^1 \; \sim O(1), \\
		& \Gamma_{13}^1=\Gamma_{31}^1 \; \sim O(\delta),\quad \Gamma_{33}^1 \; \sim O(\delta),\\
		& \Gamma_{11}^2 \; \sim O(1),\quad 
		\Gamma_{33}^2 \; \sim O(1), \\
		& \Gamma_{11}^3 \; \sim O(\delta),\quad \Gamma_{13}^3=\Gamma_{31}^3 \; \sim O(\delta), \\
		& \Gamma_{23}^3=\Gamma_{32}^3 \; \sim O(1),\quad \Gamma_{33}^3 \; \sim O(\delta), \\
		& \text{else of } \Gamma_{jk}^i=0, \quad i,j,k=1,2,3.
	\end{aligned}
\end{equation}
This implies that the maximum order of magnitude of $\Gamma^{i}_{jk} \bar{u}^{k}$ is $O(1)$, which is much smaller than $O(\delta^{-1})$. Consequently, $\Gamma^{i}_{jk} u^{k}$ does not influence the leading-order behavior of $\nabla_{j}\bar{u}^{i}$. Hence,
\begin{equation}
	\nabla_j \bar{u}^i \sim: \frac{\partial \bar{v}_s}{\partial x_n} \sim O(\frac{1}{\delta}), \quad i,j=1,2,3,
\end{equation}
where the symbol $\sim:$ denotes the maximum order of magnitude. This shows that the gradients of the physical variables in the orthogonal curvilinear coordinate system have the same order of magnitude as those in a Cartesian coordinate system. The resulting order-of-magnitude estimates for the corresponding physical variables are
\begin{equation}
	\begin{aligned}
		& \nabla_j \left(\frac{\mu}{Pr} \nabla_j \bar{H}\right)  \sim: \frac{\partial}{\partial x_n} (\mu \frac{\partial \bar{H}}{\partial x_n}) \sim \frac{\partial}{\partial x_n} (\mu \frac{\partial \bar{v}_s^2}{\partial x_n}) \sim O(1), \\
		& \nabla_j \left[\mu ( \bar{u}^j \bar{\Theta}) \right] \sim: \frac{\partial}{\partial x_s} (\mu \bar{v}_s \frac{\partial \bar{v}_s}{\partial x_s}) \sim O(\delta^2), \\
		& \nabla_j \left[\mu ( \overline{\Theta' (u^j)'})\right] \sim: \frac{\partial}{\partial x_s} (\mu \frac{\partial \overline{v_n' v_s'}}{\partial x_n}) \sim O(\delta^2), \\
		& \nabla_j \left[\mu \nabla_j (\bar{u}^k \bar{u}^k) \right] \sim: \frac{\partial}{\partial x_n} (\mu \frac{\partial \bar{v}_s^2}{\partial x_n}) \sim O(1), \\
		& \nabla_j \left[\mu \nabla_j (\overline{(u^k)' (u^k)'}) \right] \sim: \frac{\partial}{\partial x_n} (\mu \frac{\partial \overline{v_s'v_s'}}{\partial x_n}) \sim O(\delta^2), \\
		& \nabla_j \left[\mu \left(\bar{u}^k \nabla_k \bar{u}^j \right) \right] \sim: \frac{\partial}{\partial x_n} (\mu \bar{v}_s \frac{\partial \bar{v}_n}{\partial x_s}) \sim O(\delta^2), \\
		& \nabla_j \left[\mu \left(\overline{(u^k)'\nabla_k (u^j)'}\right) \right] \sim: \frac{\partial}{\partial x_n} (\mu \frac{\partial \overline{v_s'v_n'}}{\partial x_s}) \sim O(\delta^2), \\
		& \nabla_j \left[ \overline{H'(u^j)'} \right] \sim: \frac{\partial}{\partial x_n} \left[ \overline{h'v_n'} + \bar{v}_s \overline{v_s'v_n'} \right] \sim O(1).
	\end{aligned}	
	\label{eqn:order_analy}	
\end{equation}
Neglecting all terms whose order of magnitude is smaller than $O(1)$, we obtain the total-enthalpy equation for the turbulent boundary layer:
\begin{equation}
	\nabla_j \left( \overline{\rho u^j} \bar{H} \right)
	= \frac{\partial}{\partial x_n} (\frac{\mu}{Pr} \frac{\partial \bar{H}}{\partial x_n})
	+ \frac{\partial}{\partial x_n} \left(\mu (1-\frac{1}{Pr}) \frac{\partial }{\partial x_n} \frac{\bar{v}_s^2}{2} -\bar{\rho} \overline{H'v_n'} \right).
	\label{eqn:total_enthalpy}
\end{equation}

By introducing the eddy viscosity $\mu_t$ and the turbulent heat-conduction coefficient $k_t$, we write
\begin{equation}
	\begin{aligned}
		-\bar{\rho} \overline{v_s'v_n'} &= \mu_t \frac{\partial \bar{v}_s}{\partial x_n}, \\
		-\bar{\rho} \overline{h'v_n'} &= \frac{k_t}{C_p} \frac{\partial \bar{h}}{\partial x_n}.
	\end{aligned}
\end{equation}
We then define the turbulent Prandtl number $Pr_t$ as
\begin{equation}
	Pr_t=\frac{\mu_t C_p}{k_t}=\dfrac{\bar{\rho} \overline{v_s'v_n'}}{\bar{\rho} \overline{h'v_n'}} \dfrac{\frac{\partial \bar{h}}{\partial x_n}}{\frac{\partial \bar{v}_s}{\partial x_n}}.
	\label{eqn:T_Prandtl_number}
\end{equation}
Using this definition, the term $-\bar{\rho}\,\overline{H' v_n'}$ can be rewritten as
\begin{equation}
	\begin{aligned}
		-\bar{\rho} \overline{H'v_n'} &=-\bar{\rho} \overline{v_s'v_n'} \left[\dfrac{1}{Pr_t} \dfrac{\frac{\partial \bar{H}}{\partial x_n}}{\frac{\partial \bar{v}_s}{\partial x_n}}+ \bar{v}_s \left(1-\dfrac{1}{Pr_t}\right) \right] \\
		&=\frac{\mu_t}{Pr_t}\dfrac{\partial \bar{H}}{\partial x_n} + \mu_t \left(1-\dfrac{1}{Pr_t}\right) \dfrac{\partial}{\partial x_n} \frac{\bar{v}_s^2}{2}.	 	
	\end{aligned}
	\label{eqn:Hv_n}	
\end{equation}
Substituting equation~\eqref{eqn:Hv_n} into equation~\eqref{eqn:total_enthalpy}, we obtain
\begin{equation}
	\nabla_j  ( \overline{\rho v^j} \bar{H} ) = 
	\frac{\partial R_T}{\partial x_n},
	\label{eqn:total_enthalpy_n}
\end{equation}
where $R_T(\mu,\mu_t,Pr,Pr_t,\bar{H})$ is defined as
\begin{equation*} 
	R_T=(\frac{\mu}{Pr}+\frac{\mu_t}{Pr_t}) \frac{\partial \bar{H}}{\partial x_n} + (\mu (1-\frac{1}{Pr})+\mu_t (1-\frac{1}{Pr_t}))  \frac{\partial }{\partial x_n} \frac{\bar{v}_s^2}{2}.		
	\label{supp:eqn:Rn_def}
\end{equation*}
Thus, the derivation is complete.

\section{Details of the existence proof}\label{sec:supp-existence}

This section supplies the details of Steps~2, 3, and 5 in the proof of THEOREM~\ref{th:existence-full}. We use the notation introduced in \eqref{eq:existence-data-full}--\eqref{eq:existence-weak-full}; constants denoted by $C$ may change from line to line but depend only on the structural data.

\subsection*{\emph{Step 2: a uniform $L^\infty$ estimate by Moser iteration
\cite{han2016nonlinear}}}

This step we give uniform $L^\infty$ estimate of $H$. Although the regularity assumptions on the boundary functions $H_b$ and $f$ in Section \ref{sec:notations and assumptions} are sufficiently high, in this step we only require $H_b \in W^{1,\infty}(\Gamma_D)$ and $f \in L^r(\Gamma_N)$ with $r > n-1$.

\paragraph{A uniform $\mathcal H^1$ a priori estimate}
We first record the estimate that supplies the $L^2$ bound needed below and, more importantly, is uniform along the Leray--Schauder homotopy.
Let $G\in W^{1,\infty}(\Omega)$ be a fixed lifting of the Dirichlet datum, so that $G=H_b$ on $\Gamma_D$, and set $h=H-G$. Such a lifting is available under the stated regularity assumptions on $H_b$. We assume throughout the
continuation argument that
\begin{equation*}
    \operatorname{div}(\rho\mathbf V)=0\quad\text{in }\Omega,
    \qquad \mathbf V=\mathbf 0\quad\text{on }\Gamma_N.
\end{equation*}
Since $\mu(1-1/Pr)=\mu-a$, the growth assumptions imply
\begin{equation}
    |\mathbf g_1(x,H)|
    \leq C\left(1+|H|^{\tilde \eta}\right),
    \qquad \frac12 \le \tilde \eta<1.
    \label{eq:existence-g1-sublinear-full}
\end{equation}
Testing the weak formulation by $h$ can be understood as, first for bounded truncations of $h$ and then by passage to the limit. Since $h=0$ on $\Gamma_D$, these truncations are admissible test functions. Using $H=h+G$ and $\nabla H=\nabla h+\nabla G$ in
\eqref{eq:existence-weak-full} gives
\begin{align}
 \int_\Omega a(x,H)|\nabla h|^2\,dx
 &=\int_\Omega \rho\mathbf V G\cdot\nabla h\,dx
   -\int_\Omega \mathbf g_1(x,H)\cdot\nabla h\,dx \notag\\
 &\quad+\int_{\Gamma_N}fh\,dS
   -\int_\Omega a(x,H)\nabla G\cdot\nabla h\,dx,
 \label{eq:existence-h1-tested-full}
\end{align}
where the term containing $h$ in the transport contribution has vanished because
\begin{equation*}
    \int_\Omega \rho\mathbf V\,h\cdot\nabla h\,dx=0,
\end{equation*}
indeed,
\begin{equation*}
 \int_\Omega \rho\mathbf V\,h\cdot\nabla h\,dx
 =\frac12\int_{\partial\Omega}h^2\rho\mathbf V\cdot n\,dS
  -\frac12\int_\Omega h^2\operatorname{div}(\rho\mathbf V)\,dx=0.
\end{equation*}
The ellipticity assumption and Cauchy--Young's inequality imply, for any sufficiently small $\varepsilon>0$,
\begin{align*}
 \lambda\|\nabla h\|_2^2
 &\leq \varepsilon\|\nabla h\|_2^2
      +C_\varepsilon\|\rho\mathbf V G\|_2^2
      +\varepsilon\|\nabla h\|_2^2
      +C_\varepsilon\|\mathbf g_1(x,H)\|_2^2 \\
 &\quad+\varepsilon\|\nabla h\|_2^2
      +C_\varepsilon\|a(x,H)\nabla G\|_2^2
      +\left|\int_{\Gamma_N}fh\,dS\right|.
\end{align*}
For the boundary term, we retain the natural $L^r$--$L^{r'}$ pairing, where
\begin{equation*}
    r'=\frac{r}{r-1}.
\end{equation*}
When $n>2$, the trace theorem \cite{evans2022partial} gives
\begin{equation*}
   \mathcal H^1(\Omega)\hookrightarrow L^{q_\partial}(\partial\Omega),
    \qquad q_\partial=\frac{2(n-1)}{n-2}.
\end{equation*}
Moreover, $r>n-1$ implies
\begin{equation*}
    r'=\frac{r}{r-1}<\frac{n-1}{n-2}<
    \frac{2(n-1)}{n-2}=q_\partial.
\end{equation*}
Since $\Gamma_N$ has finite measure, the finite-measure embedding of boundary Lebesgue spaces and the mixed Poincare inequality yield
\begin{equation*}
 \|h\|_{L^{r'}(\Gamma_N)}
 \leq C\|h\|_{\mathcal H^1(\Omega)}
 \leq C\|\nabla h\|_{L^2(\Omega)}.
 \end{equation*}
When $n=2$, the trace belongs to every finite $L^q(\partial\Omega)$
space, so the same estimate holds for every finite $r'>1$. Consequently,
Holder's inequality and Young's inequality imply
\begin{equation}
\begin{aligned}
 \left|\int_{\Gamma_N}fh\,dS\right|
 &\leq \|f\|_{L^r(\Gamma_N)}\|h\|_{L^{r'}(\Gamma_N)}
 \leq C\|f\|_{L^r(\Gamma_N)}\|\nabla h\|_{L^2(\Omega)} \\
 &\leq \varepsilon\|\nabla h\|_{L^2(\Omega)}^2
      +C_\varepsilon\|f\|_{L^r(\Gamma_N)}^2.
\end{aligned}
 \label{eq:fh}
\end{equation}
where $C_\varepsilon$ depends on the trace and mixed Poincare constants,
$r$, and $\varepsilon$, but not on $f$.
On the bounded range under consideration,
the growth assumptions and the boundedness of $\nabla(u^2/2)$ yield
\begin{equation*}
 \|\mathbf g_1(x,H)\|_2^2
 \leq C\int_\Omega(1+|H|^{2\tilde\eta})\,dx
 \leq C\left(1+\|H\|_{L^{2\tilde\eta}(\Omega)}^{2\tilde \eta}\right).
\end{equation*}
 The transport lifting term is bounded uniformly because $G$ and
 $\rho\mathbf V$ are prescribed. The diffusion lifting term is estimated
 using the same growth condition as follows:
 \begin{equation*}
     \|a(x,H)\nabla G\|_2^2
     \leq C\|\nabla G\|_{L^\infty(\Omega)}^2
        \int_\Omega(1+|H|^{2\tilde\eta})\,dx
     \leq C\left(1+\|H\|_{L^{2\tilde\eta}(\Omega)}^{2\tilde\eta}\right).
 \end{equation*}
 Thus this term has the same sublinear dependence on $H$ as the
 $\mathbf g_1$ term. Choosing $\varepsilon$
 small enough to absorb all gradient terms into the left-hand side, we
obtain
\begin{equation}
    \|\nabla h\|_{L^2(\Omega)}^2
    \leq C\left(1+\|H\|_{L^{2\tilde\eta}(\Omega)}^{2\tilde\eta}\right).
    \label{eq:existence-h1-energy-full}
\end{equation}
Here and below, the constant depends on the prescribed data, the fixed
lifting, and the structural constants, but not on the continuation
parameter. Since $|\Gamma_D|>0$, the mixed Poincare inequality gives
\[
    \|H-G\|_{L^2(\Omega)}
    \leq C\|\nabla(H-G)\|_{L^2(\Omega)}.
\]
Because $\Omega$ is bounded and $2\tilde\eta\ge1$, finite-measure embedding and
$H=h+G$ yield
\begin{equation*}
    \|H\|_{L^{2\tilde\eta}(\Omega)}
    \leq C\left(1+\|\nabla h\|_{L^2(\Omega)}\right).
\end{equation*}
Consequently, with $X=\|\nabla h\|_{L^2(\Omega)}$,
\[
    X^2\leq C\left(1+X^{2\tilde\eta}\right).
\]
Since $2\tilde\eta<2$, Young's inequality implies that $X$ is bounded by a
constant independent of the homotopy parameter. Therefore,
\begin{equation}
    \|H\|_{\mathcal H^1(\Omega)}
    \leq C.
    \label{eq:existence-h1-apriori-full}
\end{equation}
This estimate applies uniformly to every fixed point of the
Leray--Schauder homotopy. In particular, it supplies the $L^2$ bound
used in the Moser iteration below.

Set
\begin{equation*}
 K_+=\max\left\{0,\operatorname*{ess\,sup}_{\Gamma_D}H_b\right\},
 \qquad w=(H-K_+)^+,
 \qquad y=1+w.
\end{equation*}
For $p\geq2$ and $l>0$, let $w_l=\min\{w,l\}$ and use the bounded
admissible test function
\begin{equation*}
 \varphi_l=(1+w_l)^{p-1}-1.
\end{equation*}
On $\{0<w<l\}$,
\begin{equation}
 \nabla\varphi_l=(p-1)y^{p-2}\nabla y,
 \qquad \nabla H=\nabla w=\nabla y.
 \label{eq:existence-moser-gradient-full}
\end{equation}
Substitution into \eqref{eq:existence-weak-full}, followed by $l\to\infty$,
gives
\begin{equation}
 \lambda(p-1)\int_\Omega y^{p-2}|\nabla y|^2\,dx
 \leq |I_{\rm tr}|+|I_1|+|I_N|,
 \label{eq:existence-moser-energy-full}
\end{equation}
where
\begin{align}
 I_{\rm tr}&=(p-1)\int_{\{H>K_+\}}\rho\mathbf V H\cdot\nabla y\,
 y^{p-2}\,dx, \label{eq:existence-moser-transport-full}\\
 I_1&=-(p-1)\int_{\{H>K_+\}}\mathbf g_1(x,H)\cdot\nabla y\,
 y^{p-2}\,dx, \label{eq:existence-moser-g1-full}\\
 I_N&=\int_{\Gamma_N}f(y^{p-1}-1)\,dS.
 \label{eq:existence-moser-boundary-full}
\end{align}
Define $\Phi_p(H)=0$ for $H\leq K_+$ and
\begin{equation*}
 \Phi_p'(H)=(p-1)H[1+(H-K_+)]^{p-2}\quad(H>K_+).
\end{equation*}
The continuity equation and the boundary conditions imply
\begin{equation}
 I_{\rm tr}=\int_\Omega\rho\mathbf V\cdot\nabla\Phi_p(H)\,dx
 =\int_{\partial\Omega}\Phi_p(H)\rho\mathbf V\cdot n\,dS
 -\int_\Omega\Phi_p(H)\operatorname{div}(\rho\mathbf V)\,dx=0.
 \label{eq:existence-transport-cancel-full}
\end{equation}
Young's inequality and \eqref{eq:existence-g1-bound-full} give
\begin{align}
 |I_1|&\leq(p-1)\int_\Omega|\mathbf g_1|y^{p-2}|\nabla y|\,dx \notag\\
 &\leq\frac{\lambda(p-1)}4\int_\Omega y^{p-2}|\nabla y|^2\,dx
 +C_{K_+}(p-1)\int_\Omega y^p\,dx.
 \label{eq:existence-moser-young-full}
\end{align}

We next derive the estimate for the Neumann term. Put
\begin{equation*}
 Z=y^{p/2},\qquad Z_0=Z-1,\qquad
 q_p=\frac{2(p-1)}p,\qquad r'=\frac r{r-1}.
\end{equation*}
Since $y^{p-1}=Z^{q_p}$ and $Z=1+Z_0$, H\"older's inequality yields
\begin{equation}
 |I_N|
 \leq C\|f\|_{L^r(\Gamma_N)}
 \left(1+\|Z_0\|_{L^{q_pr'}(\Gamma_N)}^{q_p}\right).
 \label{eq:supp-moser-trace-holder}
\end{equation}
Write
\begin{equation*}
 s_p:=q_pr'=\frac{2(p-1)}p\frac r{r-1}.
\end{equation*}
The finite initial range is handled first. For $p=2$, we have
$q_2=1$ and $s_2=r'$. If $r\geq2$, then $r'\leq2$, and the standard trace theorem \cite{evans2022partial} followed by the finite-measure embedding
$L^2(\Gamma_N)\hookrightarrow L^{r'}(\Gamma_N)$ gives
\begin{align}
 \|Z_0\|_{L^{r'}(\Gamma_N)}
 &\leq C\|Z_0\|_{\mathcal H^1(\Omega)}
 \leq C\left(\|Z_0\|_2+\|\nabla Z_0\|_2\right),\notag\\
 |I_N|&\leq C\|f\|_{L^r(\Gamma_N)}
 \left(1+\|Z_0\|_2+\|\nabla Z_0\|_2\right)\notag\\
 &\leq \epsilon_0\|\nabla Z_0\|_2^2
 +C_{\epsilon_0}(1+\|f\|_{L^r(\Gamma_N)})^2(1+\|Z_0\|_2)^2.
 \label{eq:supp-moser-initial-trace}
\end{align}
If $1<r<2$, then $r'>2$, so $p=2$ is already in the higher-exponent
trace branch below. More generally, for $2\leq p\leq r$ one has
$s_p\leq2$; the same trace theorem, the finite-measure embedding, and
Young's inequality give an estimate of the form
\begin{equation*}
 |I_N|\leq\epsilon_0\|\nabla Z_0\|_2^2
 +C_{\epsilon_0}(1+\|f\|_{L^r(\Gamma_N)})^2(1+\|Z_0\|_2)^2.
\end{equation*}
Thus the initial energy estimate is available before the iteration enters the
higher-exponent range. For the trace Gagliardo--Nirenberg interpolation
branch used below, we take $s_p>2$. This condition is equivalent to
\begin{equation}
 q_pr'>2
 \quad\Longleftrightarrow\quad
 \frac{p-1}{p}\frac r{r-1}>1
 \quad\Longleftrightarrow\quad p>r.
 \label{eq:supp-moser-trace-exponent}
\end{equation}
The following trace Gagliardo--Nirenberg inequality is a standard consequence
of the trace interpolation theorem; see, for example, \cite{leoni2017sobolev}:
\begin{equation}
 \begin{aligned}
 \|Z_0\|_{L^{q_pr'}(\Gamma_N)}
 &\leq C\|\nabla Z_0\|_2^{\theta_p}
 (1+\|Z_0\|_2)^{1-\theta_p}+C(1+\|Z_0\|_2),\\
 \theta_p&=\max\left\{0,\frac n2-\frac{n-1}{s_p}\right\}
  =\max\left\{0,\frac n2-\frac{n-1}{q_pr'}\right\}.
 \end{aligned}
 \label{eq:supp-moser-trace-interpolation}
\end{equation}
%
More importantly,
\begin{equation*}
 m_p:=q_p\theta_p<2,
 \qquad
 \sup_{p\geq2}m_p\leq1+\frac{n-1}{r}<2,
\end{equation*}
where the last strict inequality is exactly the assumption $r>n-1$.
Applying Young's inequality to
$\|f\|_r\|\nabla Z_0\|_2^{m_p}(1+\|Z_0\|_2)^{q_p-m_p}$
in \eqref{eq:supp-moser-trace-holder}, uniformly for $p\geq2$, gives,
for every $\epsilon_0>0$,
\begin{equation}
 |I_N|\leq\epsilon_0\|\nabla Z_0\|_2^2
 +C\epsilon_0^{-\sigma_N}
 (1+\|f\|_{L^r(\Gamma_N)})^{\tau_N}(1+\|Z_0\|_2)^2,
 \label{eq:existence-moser-trace-full}
\end{equation}
where one may take any uniform exponents satisfying
\begin{equation*}
 \sigma_N\geq\sup_{p\geq2}\frac{m_p}{2-m_p},
 \qquad
 \tau_N\geq\sup_{p\geq2}\frac{2}{2-m_p}.
\end{equation*}
This proves the asserted trace estimate and also shows explicitly why the
threshold $r>n-1$ is needed.

Since
\begin{equation*}
 |\nabla Z|^2=\frac{p^2}{4}y^{p-2}|\nabla y|^2,
\end{equation*}
we choose $\epsilon_0$ small enough to absorb the first term in
\eqref{eq:existence-moser-trace-full} into the left-hand side of
\eqref{eq:existence-moser-energy-full}. The mixed Poincar\'e--Sobolev inequality \cite{evans2022partial} then gives
\begin{equation}
 \|y\|_{L^{p\chi}(\Omega)}
 \leq C_1^{2/p}p^{\gamma/p}\|y\|_{L^p(\Omega)},
 \qquad \chi=\frac{n}{n-2}>1,
 \label{eq:existence-moser-recursion-full}
\end{equation}
for $n>2$, with any fixed $\chi>1$ when $n=2$. Taking
$p_j=2\chi^j$ and iterating, the products converge because
$\sum_jp_j^{-1}<\infty$ and $\sum_j(\log p_j)/p_j<\infty$. Repeating the
same argument for $-H$ yields
\begin{equation}
 \|H\|_{L^\infty(\Omega)}
 \leq C\left(1+\|H\|_{L^2(\Omega)}+\|H_b\|_{L^\infty(\Gamma_D)}
 +\|f\|_{L^r(\Gamma_N)}+\|\mathbf g_1\|_{L^2(\Omega)}\right).
 \label{eq:existence-linf-full}
\end{equation}

It is worth to note that the mathematical extension used in the truncation argument is different from the physical constitutive laws. In the physical problem, the total enthalpy is strictly positive. We restrict attention to
physically admissible boundary data and prescribed physical fields; under these conditions, the resulting total-enthalpy solution remains in the physical range and is therefore a physical solution of the original problem.
For the auxiliary truncation estimates involving the negative part, we use fixed extensions
\begin{equation*}
    \widetilde\mu\quad\text{and}\quad\widetilde{Pr}
\end{equation*}
of the constitutive functions to the whole real line. The extensions are chosen to be $C^1$, positive, and to preserve
\begin{equation*}
    \frac{\widetilde\mu}{\widetilde{Pr}}\geq\lambda>0
\end{equation*}
and the sublinear growth bound in \eqref{eq:existence-growth-full}. They
are introduced solely for the auxiliary mathematical problem and do not represent a physical continuation of the constitutive laws. Once the solution is known to remain in the physical positive-enthalpy range, the extended and physical problems coincide, which is guaranteed by the uniqueness theorem in Section \ref{sec:Theory and technology} of the main text.

\subsection*{\emph{Step 3: H\"older continuity by a mixed-boundary oscillation estimate}\\
\emph{\cite{chen1998second}}}

Fix $P\in\overline\Omega$ and write
$\Omega_t=\Omega\cap B_t(P)$ and $\Sigma_t=\Gamma_N\cap B_t(P)$. At a
Dirichlet--Neumann junction assume the uniform thickness condition
\begin{equation}
 \mathcal{M}ess(\Gamma_D\cap B_t(P))\geq c_Dt^{n-1},
 \qquad 0<t<R_0.
 \label{eq:existence-thickness-full}
\end{equation}
$R_0>0$ is a fixed geometric radius below which the Dirichlet boundary thickness condition holds uniformly near the Dirichlet–Neumann junction.

For later convenience, we define
$\mathcal D(R)$ as 
\begin{equation*}
	\mathcal{D}(R) = R(1+M) + R\|f\|_{L^\infty(\Sigma_R)} + \left[ M R \|f\|_{L^\infty(\Sigma_R)} \right]^{1/2}.
\end{equation*}
The details of $\mathcal D(R)$ will be described below and $M=\|H\|_{L^\infty}$ is the upper bound of $H$.
Then we have following lemma.

  \begin{lemma}[Quantitative mixed-boundary measure-to-oscillation estimate]
\label{lem:supp-mixed-boundary-oscillation}
  Let $H$ be a bounded weak solution satisfying the uniform ellipticity and the uniform Dirichlet thickness condition. In addition, by the regularity assumptions in Section \ref{sec:notations and assumptions},
   the Neumann boundary function $f \in L^{\infty}(\Gamma_N)$, then there are $C>0$ and
  $\eta\in(0,1)$, independent of $P$ and $R$, such that
\begin{equation}
  \operatorname*{osc}_{\Omega\cap B_{R/2}(P)}H
  \leq (1-\eta) \operatorname*{osc}_{\Omega\cap B_R(P)}H+C\mathcal D(R)
  +C\operatorname*{osc}_{\Gamma_D\cap B_R(P)}H_b.
\end{equation}
\end{lemma}

\begin{proof}
Fix $P\in\overline\Omega$ and write
$\Omega_t=\Omega\cap B_t(P)$ and $\Sigma_t=\Gamma_N\cap B_t(P)$. Fix
$0<r<R$ and choose $\eta\in C_c^1(B_R(P))$ such that
$0\leq\eta\leq1$, $\eta=1$ on $B_r(P)$, and
$|\nabla\eta|\leq C/(R-r)$. Put
\begin{equation*}
 m^+=\operatorname*{ess\,sup}_{\Omega_R}H,
 \qquad m^-=\operatorname*{ess\,inf}_{\Omega_R}H,
 \qquad \omega=m^+-m^-.
\end{equation*}
If $\omega=0$, the assertion is immediate. We therefore assume $\omega>0$.
When the Dirichlet portion is present, set
\begin{equation*}
 b^+=\operatorname*{ess\,sup}_{\Gamma_D\cap B_R(P)}H_b,
 \qquad b^- =\operatorname*{ess\,inf}_{\Gamma_D\cap B_R(P)}H_b,
 \qquad \omega_D=b^+-b^-;
\end{equation*}
otherwise set $\omega_D=0$.

 For $k\geq b^+$, put
 \begin{equation*}
  z=(H-k)^+,
  \qquad E_k(t)=\{H>k\}\cap\Omega_t,
  \qquad E_k^\partial(t)=\{H>k\}\cap\Sigma_t.
 \end{equation*}
 Then $\eta^2z$ has zero trace on $\Gamma_D$ and is an admissible test
 function. Substituting it into \eqref{eq:existence-weak-full} gives
 \begin{align}
  \int_{E_k(R)}a\eta^2|\nabla z|^2\,dx
  &=-2\int_{E_k(R)}a\eta z\nabla z\cdot\nabla\eta\,dx
  +\int_{E_k(R)}\rho\mathbf V(k+z)\cdot\nabla(\eta^2z)\,dx \notag\\
  &\quad-\int_{E_k(R)}\mathbf g_1(x,H)\cdot\nabla(\eta^2z)\,dx
  +\int_{E_k^\partial(R)}f\eta^2z\,dS.
  \label{eq:supp-caccioppoli-identity}
 \end{align}
 The constant part of the transport term vanishes because
 \begin{equation*}
  k\int_\Omega\rho\mathbf V\cdot\nabla(\eta^2z)\,dx=0,
 \end{equation*}
 by $\operatorname{div}(\rho\mathbf V)=0$ and the boundary conditions. The
 remaining part satisfies
 \begin{align*}
  \int_\Omega\rho\mathbf Vz\cdot\nabla(\eta^2z)\,dx
  &=\int_\Omega\rho\mathbf V\cdot\nabla\left(\frac{\eta^2z^2}{2}\right)dx
  +\int_\Omega\eta z^2\rho\mathbf V\cdot\nabla\eta\,dx\\
  &=\int_\Omega\eta z^2\rho\mathbf V\cdot\nabla\eta\,dx.
 \end{align*}
 Let $\lambda\leq a(x,H)\leq\Lambda$ on the bounded range of $H$. Young's
 inequality gives
 \begin{align*}
  2\left|\int a\eta z\nabla z\cdot\nabla\eta\,dx\right|
  &\leq\frac\lambda8\int\eta^2|\nabla z|^2\,dx
  +C\int z^2|\nabla\eta|^2\,dx,\\
  \left|\int\eta z^2\rho\mathbf V\cdot\nabla\eta\,dx\right|
  &\leq C\int |\rho\mathbf V|^2z^2\,dx
  +C\int z^2|\nabla\eta|^2\,dx.
 \end{align*}
 Moreover, since $|\mathbf g_1(x,H)|\leq C(1+M)$,
 \begin{align*}
  \left|\int\mathbf g_1(x,H)\cdot\nabla(\eta^2z)\,dx\right|
  &\leq\frac\lambda8\int\eta^2|\nabla z|^2\,dx
  +C(1+M)^2|E_k(R)|\\
  &\quad+C\int z^2|\nabla\eta|^2\,dx.
 \end{align*}
 Absorbing the two gradient terms into the left-hand side of
 \eqref{eq:supp-caccioppoli-identity}, using
 $|\nabla\eta|\leq C/(R-r)$, and recalling that $\eta=1$ on
 $B_r(P)$ gives
 \begin{align}
  \int_{E_k(r)}|\nabla z|^2\,dx
  &\leq \frac{C}{(R-r)^2}\int_{E_k(R)}z^2\,dx
  +C(1+M)^2|E_k(R)| \notag\\
  &\quad+C\|\rho\mathbf V\|_{L^\infty(\Omega_R)}^2
        \int_{E_k(R)}z^2\,dx+C\mathcal N_f(k,R),
  \label{eq:existence-caccioppoli-full}
 \end{align}
 where
 \begin{equation*}
  \mathcal N_f(k,R):=
  \left|\int_{E_k^\partial(R)}f\eta^2z\,dS\right|.
 \end{equation*}

  We first isolate the one estimate that produces the superlinear measure
  decay. The relative isoperimetric inequality \cite{adams2003jjf} and the
  Dirichlet thickness condition give, for truncations $v$ with zero Dirichlet
  trace,
\begin{equation}
 \|v\|_{L^{2\chi}(\Omega_R)}^2
 \leq C_{\rm S}\int_{\Omega_R}|\nabla v|^2\,dx,
 \qquad \chi=\frac n{n-2},
 \label{eq:supp-degiorgi-mixed-sobolev}
\end{equation}
  when $n>2$. For $n=2$, use the scaled finite-exponent Sobolev inequality
  with the fixed exponent $q$. Here $q$ is any fixed finite exponent for which
  the two-dimensional Sobolev embedding
  $W^{1,2}(\Omega_R)\hookrightarrow L^q(\Omega_R)$ holds. We choose $q>4$ so
  that $\theta_2=1-2/q>1/2$; in particular,
  $1+\theta_2>3/2>1$, which is the strict superlinear gain needed in the
  level-set iteration, and $\theta_2$ will be introduced below. Holder's inequality on the support of $v$ gives the unified support estimate
  \cite{adams2003jjf}
  \begin{equation}
  \int_{\Omega_R}v^2\,dx
  \leq C_{\rm S}R^{2-n\theta_n}
  |\{v\neq0\}|^{\theta_n}
  \int_{\Omega_R}|\nabla v|^2\,dx.
  \label{eq:supp-degiorgi-support-sobolev}
  \end{equation}
  For \(n>2\), the critical Sobolev exponent is given by \(2^* = 2n/(n-2)\). It follows from H\"older's inequality on a support set that
  \begin{equation*}
  	1 - \frac{2}{2^*} = 1 - \frac{1}{\chi} = \frac{2}{n} = \theta_n.
  \end{equation*}
  For \(n=2\), the analogous computation with a finite exponent \(q>4\) yields
  \begin{equation*}
  	1 - \frac{2}{q} = \theta_2.
  \end{equation*}
  Combining these two cases, \(\theta_n\) is expressed as the unified definition in \eqref{eq:theta_n}.
   \begin{equation}
   	\theta_n = 
   	\begin{cases} 
   		2/n, & n > 2, \\ 
   		1 - 2/q, & n = 2, 
   	\end{cases}
   	\qquad q > 4.
   	\label{eq:theta_n}
   \end{equation}
  Consequently, \(\theta_n\) corresponds exactly to the power of the normalized support measure induced by H\"older's inequality,
  and $1+\theta_n$ is the resulting power
  of $Y_k(R)$ after the Caccioppoli factor $|E_k(R)|$ is included.
  Taking
$v=\zeta(H-k)^+,\; l>k$, where $\zeta=1$ on $B_r(P)$ and
$|\nabla\zeta|\leq C/(R-r)$, gives
  \begin{equation}
   (l-k)^2|E_l(r)|
    \leq C R^{2-n\theta_n}|E_k(R)|^{\theta_n}
         \int_{\Omega_R}|\nabla(\zeta(H-k)^+)|^2\,dx.
   \label{eq:supp-degiorgi-layer-estimate}
  \end{equation}
  If $Y_k(R):=|E_k(R)|/R^n$, then the normalization of the right-hand side
  is
  \begin{equation*}
   \frac{|E_k(R)|^{\theta_n}}{R^n}
   =R^{-n(1-\theta_n)}Y_k(R)^{\theta_n}.
  \end{equation*}
  For $n>2$ this is $R^{-(n-2)}Y_k(R)^{2/n}$; for $n=2$ it is
  $R^{-2/q}Y_k(R)^{1-2/q}$. The normalization remains $R^{-n}$; the other
  powers come from the support factor.
  Put
  \begin{equation*}
   G:=\|\nabla(\eta z)\|_{L^2(\Omega_R)},
   \qquad \Delta_k:=(m^+-k)^+,
   \qquad Y_k(R):=\frac{|E_k(R)|}{R^n}.
  \end{equation*}
  We now estimate every term in the layer inequality. First,
  $z\leq\Delta_k$ in $E_k(R)$ and $|E_k(R)|=R^nY_k(R)$ give
  \begin{equation*}
   \int_{E_k(R)}z^2\,dx
   \leq \Delta_k^2|E_k(R)|.
  \end{equation*}
  Consequently, the first three terms (cutoff, source, and transport terms) in right side of
  \eqref{eq:existence-caccioppoli-full}, after multiplication by the support
  factor $|E_k(R)|^{2/n}$ and division by $R^n(l-k)^2$, are bounded by
  \begin{align*}
   &C\left(\frac{R}{R-r}\right)^2
   \frac{\Delta_k^2}{(l-k)^2}Y_k(R)^{1+\theta_n},\\
   &C\frac{R^2(1+M)^2}{(l-k)^2}Y_k(R)^{1+\theta_n},\\
   &C\frac{R^2\|\rho\mathbf V\|_{L^\infty(\Omega_R)}^2\Delta_k^2}{(l-k)^2}
   Y_k(R)^{1+\theta_n},
  \end{align*}
  respectively.
  
  It is worth noting that the factor $(l-k)^{-2}$ in the formulas above has to be suppressed. Otherwise, the iteration would blow up. This is precisely why we perform a scaling analysis on these terms, to ensure that $(l-k)^{-2}$ is either dominated by the term $\Delta_k^2$ or the scaling factor $R$ (choosing a $R$ small enough).

  For the Neumann term, the scaled $W^{1,1}$ trace theorem \cite{adams2003jjf} on the Lipschitz  patch $\Omega_R$ gives
  \begin{equation}
   \|\eta z\|_{L^1(\Sigma_R)}
   \leq C\left(\|\nabla(\eta z)\|_{L^1(\Omega_R)}
   +R^{-1}\|\eta z\|_{L^1(\Omega_R)}\right).
   \label{eq:supp-degiorgi-w11-trace}
  \end{equation}
  Since $\operatorname{supp}(\eta z)\subset E_k(R)$,
  \begin{equation*}
   \|\nabla(\eta z)\|_{L^1(\Omega_R)}\leq |E_k(R)|^{1/2}G,
   \qquad
   \|\eta z\|_{L^1(\Omega_R)}\leq\Delta_k|E_k(R)|.
  \end{equation*}
  The assumption $f\in L^\infty(\Gamma_N)$ therefore gives
  \begin{align}
   \mathcal N_f(k,R)
   &\leq \|f\|_{L^\infty(\Sigma_R)}\|\eta z\|_{L^1(\Sigma_R)} \notag\\
   &\leq C\|f\|_{L^\infty(\Sigma_R)}
   \left(|E_k(R)|^{1/2}G+R^{-1}\Delta_k|E_k(R)|\right).
   \label{eq:supp-Nf-Linfty}
  \end{align}
  Only the first term contains the gradient. Applying Young with exponents
  $2$ and $2$ gives
  \begin{equation}
   C\|f\|_{L^\infty}|E_k(R)|^{1/2}G
   \leq \varepsilon G^2
   +C_\varepsilon\|f\|_{L^\infty}^2|E_k(R)|.
   \label{eq:supp-Nf-young-22}
  \end{equation}
  The term $\varepsilon G^2$ is absorbed into the Caccioppoli energy. Combining
  both trace terms with the support factor gives the following definition of
  the boundary contribution in the normalized layer inequality:
  \begin{equation}
   \mathcal E_f(k,l;R):=
   \frac{C R^{2-n\theta_n}|E_k(R)|^{\theta_n}}
   {R^n(l-k)^2}\mathcal N_f(k,R).
   \label{eq:supp-degiorgi-Ef-definition}
  \end{equation}
  Using \eqref{eq:supp-Nf-Linfty} and
  \eqref{eq:supp-Nf-young-22}, this quantity satisfies
  \begin{equation}
   \mathcal E_f(k,l;R)
   \leq \frac{C}{(l-k)^2}
   \left[R^2\|f\|_{L^\infty(\Sigma_R)}^2
   +R\|f\|_{L^\infty(\Sigma_R)}\Delta_k\right]
   Y_k(R)^{1+\theta_n}.
   \label{eq:supp-degiorgi-boundary-dependence}
  \end{equation}
  
  Combining the cutoff, source, transport, and Neumann estimates yields the
  desired layer-to-layer inequality
  \begin{equation}
  	\begin{split}
  		Y_l(r)
  		&\leq \frac{C}{(l-k)^2}\bigg[
  		\left(\frac{R}{R-r}\right)^2\Delta_k^2
  		+R^2(1+M)^2 \\
  		&\quad +R^2\|\rho\mathbf V\|_{L^\infty(\Omega_R)}^2\Delta_k^2
  		+R^2\|f\|_{L^\infty(\Sigma_R)}^2
  		+R\|f\|_{L^\infty(\Sigma_R)}\Delta_k
  		\bigg]Y_k(R)^{1+\theta_n}.
  	\end{split}
  	\label{eq:supp-degiorgi-layer-superlinear}
  \end{equation}
  The lower truncation satisfies the same estimate.

  By the standard De Giorgi oscillation lemma \cite{ladyzhenskaya1968linear}, there exists constant $\tilde\zeta = \tilde\zeta(\lambda, c_D, M, \|f\|_{\infty}, \|\rho\mathbf{V}\|_{\infty}) \in (0,1)$ and $C$, independent of $R$, such that at least one of the following two inequalities holds.
\begin{align*}
 \operatorname*{ess\,sup}_{\Omega_{R/2}}H
 &\leq m^+-\tilde\zeta \omega
   +C(\omega_D(R)+\mathcal D(R)),\\
 \operatorname*{ess\,inf}_{\Omega_{R/2}}H
 &\geq m^-+\tilde\zeta\omega
   -C(\omega_D(R)+\mathcal D(R)).
\end{align*}
Where $\omega_D(R)$ denotes the oscillation of Dirichlet boundary data, and $\mathcal D(R)$ is 
\begin{equation*}
\mathcal{D}(R) = R(1+M) + R\|f\|_{L^\infty(\Sigma_R)} + \left[ M R \|f\|_{L^\infty(\Sigma_R)} \right]^{1/2}.
\end{equation*}
Since $\Omega_{R/2}\subset\Omega_R$, either alternative gives
\begin{equation}
 \operatorname*{osc}_{\Omega\cap B_{R/2}(P)}H
 \leq (1-\tilde\zeta) \operatorname*{osc}_{\Omega\cap B_R(P)}H
 +C\operatorname*{osc}_{\Gamma_D\cap B_R(P)}H_b+C\mathcal D(R).
 \label{eq:existence-oscillation-full}
\end{equation}

Assume now that
$\operatorname*{osc}_{\Gamma_D\cap B_R(P)}H_b\leq[H_b]_{C^{0,\beta_D}}R^{\beta_D}$.
Hence,
\begin{equation}
 \omega(R/2)\leq (1-\tilde\zeta) \omega(R)+C(R^{\beta_D}+R^{1/2}),
 \qquad
 \omega(R)=\operatorname*{osc}_{\Omega\cap B_R(P)}H.
 \label{eq:supp-degiorgi-oscillation-scalar}
\end{equation}
The dyadic recursion following from this inequality gives $\omega(R)\leq CR^\alpha$ for every
$0<\alpha<\min\{1/2,\beta_D,-\log_2(1-\tilde\zeta)\}$. 

A finite boundary and interior covering then yields
\begin{equation*}
	H\in C^{0,\alpha}(\overline\Omega)
\end{equation*}

\end{proof}

\subsection*{\emph{Step 5: Leray--Schauder fixed-point theorem} \cite{chen1998second}}

Fix $0<\beta'<\beta$ and set $X=C^{1,\beta'}(\overline\Omega)$. For
$v\in X$ and $0\leq\sigma\leq1$, define
\begin{equation}
 a_{v,\sigma}(x)=1-\sigma+\sigma a(x,v(x)),
 \qquad
 \mathbf g_{v,\sigma}(x)=\sigma\mathbf g_1(x,v(x)).
 \label{eq:existence-homotopy-full}
\end{equation}
Then
\begin{equation}
 a_{v,\sigma}(x)\geq(1-\sigma)+\sigma\lambda
 \geq\lambda_*:=\min\{1,\lambda\}>0.
 \label{eq:existence-homotopy-ellipticity-full}
\end{equation}
Define $T(v,\sigma)=H$ as the solution of
\begin{equation}
\begin{cases}
\operatorname{div}\bigl(a_{v,\sigma}\nabla H+\mathbf g_{v,\sigma}
-\sigma\rho\mathbf V H\bigr)=0&\text{in }\Omega,\\
H=\sigma H_b&\text{on }\Gamma_D,\\
a_{v,\sigma}\partial_nH=\sigma f&\text{on }\Gamma_N.
\end{cases}
\label{eq:existence-frozen-map-full}
\end{equation}
Let $G\in\mathcal H^1(\Omega)$ be a fixed extension of $H_b$ and write
$h=H-\sigma G\in\mathcal H_{
\Gamma_D}^1(\Omega)$. The associated bilinear form is
\begin{equation}
 B_{v,\sigma}(z,\varphi)
 =\int_\Omega a_{v,\sigma}\nabla z\cdot\nabla\varphi\,dx
 -\sigma\int_\Omega\rho\mathbf Vz\cdot\nabla\varphi\,dx.
 \label{eq:existence-bilinear-full}
\end{equation}
For $z\in\mathcal H_{\Gamma_D}^1(\Omega)$, the transport term is skew:
\begin{equation}
 \int_\Omega\rho\mathbf Vz\cdot\nabla z\,dx
 =\frac12\int_{\partial\Omega}z^2\rho\mathbf V\cdot n\,dS
 -\frac12\int_\Omega z^2\operatorname{div}(\rho\mathbf V)\,dx=0.
 \label{eq:existence-skew-full}
\end{equation}
Therefore the mixed Poincar\'e inequality gives
\begin{equation}
 B_{v,\sigma}(z,z)
 \geq\lambda_*\|\nabla z\|_2^2
 \geq c_*\|z\|_{\mathcal H^1(\Omega)}^2.
 \label{eq:existence-coercivity-full}
\end{equation}
The Lax--Milgram theorem \cite{evans2022partial} gives a unique weak solution for each fixed
$(v,\sigma)$, and Steps~2--4 upgrade it to $C^{1,\beta}\subset X$. Thus $T$
is well-defined.

We verify the three Leray--Schauder conditions. First, suppose
$(v_m,\sigma_m)\to(v,\sigma)$ in $X\times[0,1]$, and write
$H_m=T(v_m,\sigma_m)$ and $H=T(v,\sigma)$. On bounded subsets of $X$,
\begin{equation}
 \|a_{v_m,\sigma_m}-a_{v,\sigma}\|_{L^\infty}
 +\|\mathbf g_{v_m,\sigma_m}-\mathbf g_{v,\sigma}\|_{L^2}\to0.
 \label{eq:existence-coefficient-convergence-full}
\end{equation}
For
$Z_m=H_m-H-(\sigma_m-\sigma)G\in\mathcal H_{\Gamma_D}^1(\Omega)$,
subtracting the weak equations and testing by $Z_m$ yields
\begin{equation}
 c_*\|Z_m\|_{\mathcal H^1}^2
 \leq C_R\left(\|a_{v_m,\sigma_m}-a_{v,\sigma}\|_\infty
 +\|\mathbf g_{v_m,\sigma_m}-\mathbf g_{v,\sigma}\|_2
 +|\sigma_m-\sigma|\right)\|Z_m\|_{\mathcal H^1}.
 \label{eq:existence-continuity-energy-full}
\end{equation}
Consequently $H_m\to H$ in $\mathcal H^1(\Omega)$. The uniform Step~4
estimate and
\begin{equation}
 C^{1,\beta}(\overline\Omega)\hookrightarrow\hookrightarrow
 C^{1,\beta'}(\overline\Omega)=X
 \label{eq:existence-compact-embedding-full}
\end{equation}
upgrade the convergence to $X$ and show that $T$ is completely continuous.

Second, at $\sigma=0$, \eqref{eq:existence-frozen-map-full} becomes
\begin{equation}
 \Delta H=0\quad\text{in }\Omega,
 \qquad H=0\quad\text{on }\Gamma_D,
 \qquad \partial_nH=0\quad\text{on }\Gamma_N.
 \label{eq:existence-zero-problem-full}
\end{equation}
Testing by $H$ gives $\int_\Omega|\nabla H|^2dx=0$; the zero trace on
$\Gamma_D$ then implies
\begin{equation}
 T(v,0)=0\qquad\text{for every }v\in X.
 \label{eq:existence-zero-map-full}
\end{equation}

Third, if $H=T(H,\sigma)$, then
\begin{equation}
\begin{cases}
\operatorname{div}\left([1-\sigma+\sigma a(x,H)]\nabla H
 +\sigma\mathbf g_1(x,H)-\sigma\rho\mathbf V H\right)=0,\\
H=\sigma H_b\quad\text{on }\Gamma_D,\\
[1-\sigma+\sigma a(x,H)]\partial_nH=\sigma f\quad\text{on }\Gamma_N.
\end{cases}
\label{eq:existence-fixed-homotopy-full}
\end{equation}
The ellipticity lower bound is $\lambda_*$, independently of $\sigma$, and
the data satisfy
\begin{equation}
 |\sigma\mathbf g_1(x,H)|\leq C(1+|H|),
 \qquad \|\sigma H_b\|\leq\|H_b\|,
 \qquad \|\sigma f\|\leq\|f\|.
 \label{eq:existence-uniform-data-full}
\end{equation}
Steps~2--4 therefore give a constant independent of $\sigma$ such that
\begin{equation}
 \sup\left\{\|H\|_X:H=T(H,\sigma),\ 0\leq\sigma\leq1\right\}<\infty.
 \label{eq:existence-fixed-bound-full}
\end{equation}
Then Leray--Schauder theorem now guarantees at least one fixed point $H=T(H,1)$, which solves \eqref{eq:existence-original-full}. 

For the turbulent
equation, replace $a$ by $\mu/Pr+\mu_t/Pr_t$ and replace $\mathbf g_1$ by
\begin{equation*}
 \left[\mu\left(1-\frac1{Pr}\right)
 +\mu_t\left(1-\frac1{Pr_t}\right)\right]
 \nabla\left(\frac{\bar u^2}{2}\right).
\end{equation*}
Only the total diffusion coefficient enters the ellipticity estimate, so the
same continuation argument applies.

\bibliographystyle{siamplain}
\bibliography{references}

\end{document}